\documentclass[12pt, a4paper]{article}
\usepackage[utf8]{inputenc}
\usepackage{tensor}
\usepackage[margin=0.8in]{geometry}
\usepackage{mathtools}
\usepackage{authblk}
\usepackage{amssymb}
\usepackage{physics}
\usepackage{url}
\usepackage{amsmath}
\usepackage{appendix}
\usepackage{hyperref}
\usepackage{caption}
\usepackage{amsthm}
\usepackage{stmaryrd}
\usepackage{bigints}
\usepackage{bbold}
\newtheorem{theorem}{Theorem}[section]

\newtheorem{lemma}[theorem]{Lemma}
\newtheorem{definition}[theorem]{Definition}

\newcommand{\overbar}[1]{\mkern 1.8mu\overline{\mkern-1.8mu#1\mkern-1.8mu}\mkern 1.8mu}
\usepackage{graphicx}

\title{\textbf{Rigidity of quasilocal mass with negative cosmological constant}}
\author[1,2,3]{Virinchi Rallabhandi\thanks{rallabhandi.research@protonmail.com, v.v.rallabhandi@sms.ed.ac.uk}}
\affil[1]{School of Mathematics, University of Edinburgh}
\affil[2]{Institute of Mathematics, Polish Academy of Sciences}
\affil[3]{Department of Physics, University of Western Australia}
\date{24th of December, 2026}

\begin{document}

\maketitle

\begin{abstract}
    \noindent In recent previous work, a new quasilocal mass was developed for generic, two-dimensional, spacelike surfaces in spacetimes with negative cosmological constant. It was shown the new quasilocal mass is non-negative, equal to the Misner-Sharp mass in spherical symmetry, equal to zero for every generic surface in AdS, has an appropriate form for gravity linearised about AdS and has an appropriate limit for large spheres in asymptotically AdS spacetimes. In this paper, rigidity properties of that quasilocal mass are studied further. In particular, it is shown that a surface has zero quasilocal mass if and only if the domain of dependence of any fill-in is maximally symmetric. In addition, it is shown that a certain matrix essential to defining the mass can become singular if and only if the domain of dependence is a Siklos wave. Finally, the quasilocal mass is calculated on the Kerr-AdS horizon to illustrate the physical significance of a mild condition on the mean curvature vector required in the quasilocal mass' definition.
\end{abstract}

\newpage
\tableofcontents

\noindent\rule{\textwidth}{0.8pt}

\section{Introduction}

\noindent It has long been known that energy is a subtle concept in general relativity. While global notions of energy are now largely well understood \cite{Arnowitt1962, Bondi1962, Chrusciel2003, Chrusciel2001} and the equivalence principle immediately precludes one from defining the gravitational energy at a single point, the intermediate notion of quasilocal mass remains a topic of fervent exploration - see \cite{Szabados2009} for a review. 

In previous work \cite{Rallabhandi2026} (hereafter R26), a new definition of quasilocal mass was developed for spacetimes with negative cosmological constant based on the work for vanishing cosmological constant by Penrose \cite{Penrose1982} and especially Dougan \& Mason \cite{Dougan1991, Dougan1992}. The Dougan-Mason quasilocal mass was in turn built on Witten's seminal, spinorial proof of the positive mass theorem \cite{Witten1981}. R26 combined these ideas with those in the generalisations of the positive mass theorem to asymptotically AdS spacetimes \cite{Wang2001, Chrusciel2006} and a recent quasilocal mass-charge inequality \cite{Reall2024}. It was shown that this new quasilocal mass has a number of physically desirable properties, as reviewed below.

One such property is non-negativity. In this paper, the rigidity of this result is studied further, i.e. concrete restrictions are placed on when the quasilocal mass is zero. In short, zero mass surfaces only arise in AdS, but a certain matrix essential to defining the mass can become singular in Siklos wave spacetimes.

Both the non-negativity and rigidity results rely on a mild condition on the surface's mean curvature vector, namely $H^aH_a > -\frac{4\Lambda}{3}$\footnote{A sphere at infinity in AdS has $H^aH_a = -\frac{4\Lambda}{3}$, while every round sphere in the interior has $H^aH_a > -\frac{4\Lambda}{3}$. Thus, in a vague sense, the mean curvature condition says that the surface of interest is slightly more curved than a sphere at infinity in AdS.}. However, some of the properties proven in R26 hold even when $H^aH_a < -\frac{4\Lambda}{3}$; it was unclear if this condition is purely a limitation of the proof technique or an actual physical condition. To test this, in this paper the new quasilocal mass is calculated on the horizon of Kerr-AdS, where $H^aH_a = 0$. In this example it's shown that the mass squared can in fact be negative given sufficiently fast rotation.

\subsection{Brief review of previous results}
In the interests of self-containment, the salient constructions and results of R26 are briefly reviewed before the new results are discussed.
\begin{definition}[Quasilocal mass]
    \label{def:quasilocalMassIntroduction}
    Given a generic, 2D, spacelike surface, $S$, within a spacetime, $(M, g)$, satisfying the Einstein equation with negative cosmological constant, $\Lambda$, and matter fields satisfying the dominant energy condition, make the following constructions. Let $\{l, n, m, \overbar{m}\}$ be a Newman-Penrose tetrad adapted to $S$. Assume the null expansions of $S$ satisfy $\theta_l > 0$, $\theta_n < 0$ and $\theta_l\theta_n < \frac{2\Lambda}{3}$. Let $D_a$ be the Levi-Civita connection of $g$ and let
    \begin{align}
        \nabla_a\Psi = D_a\Psi + \mathrm{i}\sqrt{-\frac{\Lambda}{12}}\gamma_a\Psi
    \end{align}
    for any Dirac spinor, $\Psi$. Let $\Phi$ denote a Dirac spinor satisfying $\overbar{m}^a\nabla_a\Phi = 0$ on $S$ and let $\{\Phi^A\}$ be a basis of solutions. Then, define matrices, $Q^{AB}$ and $T^{AB}$, by
    \begin{align}
        Q^{AB} &= \int_Sl_an_b\left(\overline{\Phi}^A\gamma^{abc}\nabla_c\Phi^B - \overline{\nabla_c(\Phi^A)}\gamma^{abc}\Phi^B\right)\,\mathrm{d}A \\
        \mathrm{and}\,\,\,T^{AB} &= (\Phi^A)^TC^{-1}\Phi^B, \\
        \mathrm{where}\,\,\, C &= \mathrm{charge\,\,conjugation\,\,matrix}.
    \end{align}
    Finally, define the quasilocal mass as
    \begin{align}
        m(S) &= \frac{1}{16\pi}\sqrt{-\tr(QT^{-1}\overbar{Q}\overbar{T}^{-1})}.
        \label{eq:m}
    \end{align}
\end{definition}
It was shown in R26 that this quasilocal mass is well-defined and satisfies the following physically desirable properties.
\begin{itemize}
    \item $m(S) \geq 0$.
    \item $m(S) = 0$ for every generic surface in AdS.
    \item $m(S)$ coincides with the Misner-Sharp mass \cite{Misner1964} (including cosmological constant) for spherically symmetric spacetimes.
    \item For asymptotically AdS spacetimes, $m(S)$ agrees with a global notion of mass as $S$ approaches a sphere on conformal infinity, $\mathcal{I}$.
    \item For gravity linearised about AdS, $m(S)$ agrees with a reasonable notion of mass built from the energy-momentum tensor, $T_{ab}$.
\end{itemize}
The main purposes of the present paper are to further study the implications of $m(S) = 0$ and to calculate $m(S)$ for a cross-section of the Kerr-AdS horizon. 

\begin{figure}
    \centering
    \includegraphics[scale=0.5]{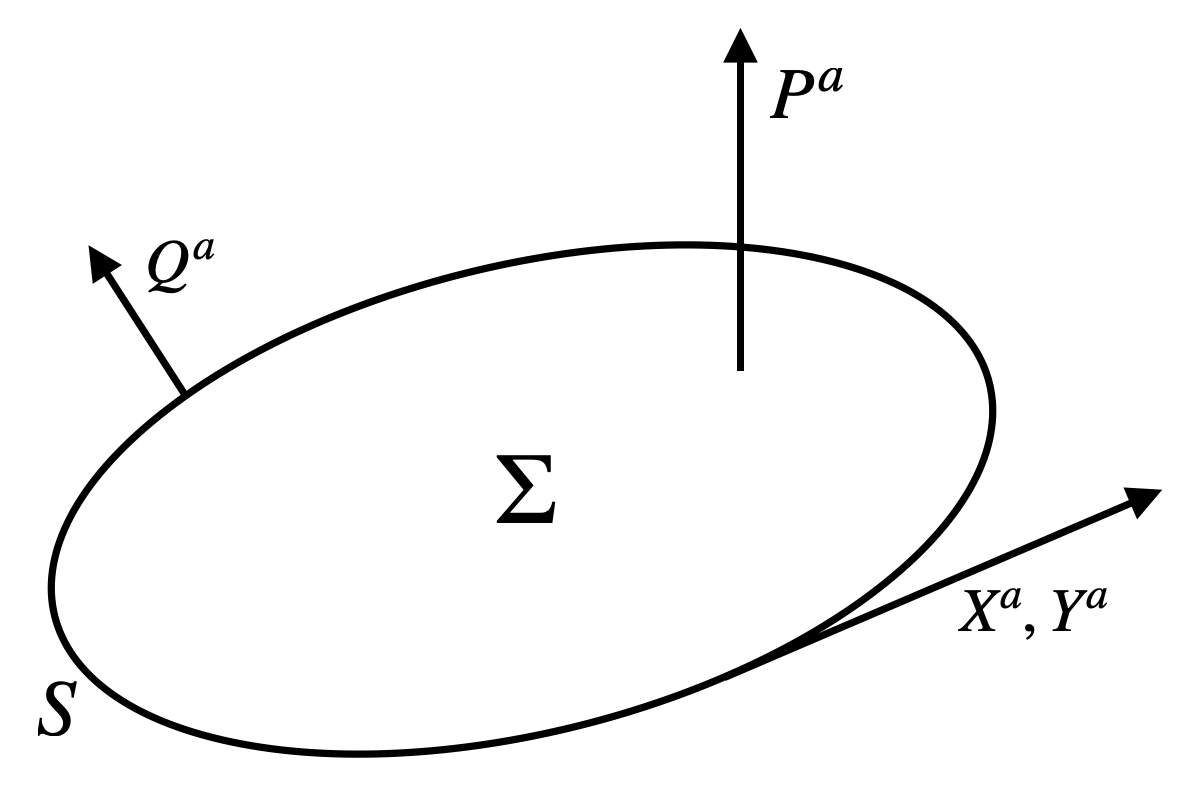}
    \caption{The set-up for defining quasilocal mass.}
    \label{fig:setup}
\end{figure}

Doing so first requires reviewing some key technical steps from R26 which are relevant to the present analysis. The set-up is illustrated in figure \ref{fig:setup}.
In particular, let $\Sigma$ be a 3D, compact, spacelike fill-in for $S$, i.e. $\partial\Sigma = S$. Let $\{P, Q, X, Y\}$ be a vierbein with $P^a$ normal to $\Sigma$, $Q^a$ normal to $S$ but tangent to $\Sigma$ and $X^a$ \& $Y^a$ tangent to $S$.

Then, introduce a Newman-Penrose (NP) tetrad \cite{Newman1962} by 
\begin{align}
        l^a &= \frac{1}{\sqrt{2}}\left(P^a + Q^a\right),\,\, n^a = \frac{1}{\sqrt{2}}\left(P^a - Q^a\right) \,\, \mathrm{and} \,\, m^a = \frac{1}{\sqrt{2}}\left(X^a - \mathrm{i}Y^a\right).
        \label{eq:NPTetrad}
    \end{align}
    Equivalently, given an NP tetrad adapted to $S$ and $\Sigma$, one could define
    \begin{align}
        &P^a = \frac{1}{\sqrt{2}}\left(l^a + n^a\right), \,\, Q^a = \frac{1}{\sqrt{2}}\left(l^a - n^a\right),\,\, X^a = \frac{1}{\sqrt{2}}\left(m^a + \overbar{m}^a\right) \nonumber \\
        &\mathrm{and} \,\, Y^a = \frac{\mathrm{i}}{\sqrt{2}}\left(m^a - \overbar{m}^a\right).
    \end{align}
A further requirement is the Geroch-Held-Penrose (GHP) formalism \cite{Geroch1973}, where everything is expanded in terms of two-component spinors. In particular, introduce a spinor dyad, $\{o, \iota\}$, such that in terms of two-component spinors,
\begin{align}
        l_{\alpha\dot{\alpha}} = o_\alpha\bar{o}_{\dot{\alpha}} \,\,\,\mathrm{and}\,\,\, n_{\alpha\dot{\alpha}} = \iota_\alpha\bar{\iota}_{\dot{\alpha}}
        \label{eq:lnDyad}
    \end{align}
    with $\iota^\alpha o_\alpha = \sqrt{2}$. Subsequently, decompose any two-component spinor, $\psi_\alpha$, as 
    \begin{align}
        &\psi_\alpha = \psi_o o_\alpha + \psi_\iota\iota_\alpha
        \label{eq:psiOPsiI}\\
        &\iff \psi_o = \frac{1}{\sqrt{2}}\iota^\alpha\psi_\alpha \,\,\,\mathrm{and} \,\,\, \psi_\iota = -\frac{1}{\sqrt{2}}o^\alpha\psi_\alpha.
    \end{align}
    Finally, in terms of the spinor dyad, choose
    \begin{align}
        m_{\alpha\dot{\alpha}} = \iota_\alpha\bar{o}_{\dot{\alpha}} \,\,\,\mathrm{and}\,\,\, \overbar{m}_{\alpha\dot{\alpha}} = o_\alpha\bar{\iota}_{\dot{\alpha}}.
        \label{eq:mDyad}
    \end{align}
Further details of the GHP formalism can be found in \cite{Geroch1973, Penrose1984, Penrose1986}. The two-component spinor conventions used here are identical to R26 and reviewed briefly later.

From R26, for an arbitrary spinor, $\Psi = (\psi_\alpha, \bar{\chi}^{\dot{\alpha}})^T$, if 
\begin{align}
    E^{ab}(\Psi) &= \overline{\Psi}\gamma^{abc}\nabla_c\Psi + \mathrm{c.c} = \overline{\Psi}\gamma^{abc}\nabla_c\Psi - \nabla_c(\overline{\Psi})\gamma^{abc}\Psi,
\end{align}
then the Lichnerowicz identity says (with $I, J, \cdots$ vierbien indices running only over 1, 2, 3)
\begin{align}
    P_aD_b(E^{ba}(\Psi)) &= 2\left(\nabla_I(\Psi)^\dagger\nabla^I\Psi - 4\pi T^{0a}\overline{\Psi}\gamma_a\Psi - (\gamma^I\nabla_I\Psi)^\dagger\gamma^J\nabla_J\Psi\right).
\end{align}
Furthermore, once integrated, Stokes' theorem and the GHP formalism can be applied to define
\begin{align}
    Q(\Psi) &= 2\int_{\Sigma}\left(\nabla_I(\Psi)^\dagger\nabla^I\Psi - 4\pi T^{0a}\overline{\Psi}\gamma_a\Psi - (\gamma^I\nabla_I\Psi)^\dagger\gamma^J\nabla_J\Psi\right)\mathrm{d}V \\
    &= 4\int_S\Big(\psi_\iota\eth\overline{\psi}_o + \overline{\psi}_\iota\bar{\eth}\psi_o - \overline{\chi}_o\eth\chi_\iota - \chi_o\bar{\eth}\overline{\chi}_\iota + \rho|\psi_o|^2 + \mu|\psi_\iota|^2 + \rho|\chi_o|^2 + \mu|\chi_\iota|^2 \nonumber \\
    &\,\,\,\,\,\,\,\,\,\,\,\,\,\,\,\,\,\, + \mathrm{i}k\sqrt{2}\big(\psi_o\chi_\iota + \psi_\iota\chi_o - \overline{\psi}_o\overline{\chi}_\iota - \overline{\psi}_\iota\overline{\chi}_o\big)\Big)\mathrm{d}A,
    \label{eq:lichnerowicz}
\end{align}
where $k = \sqrt{-\Lambda/12}$ and $\mathcal{P}, \mathcal{P}^\prime, \eth$ \& $\bar{\eth}$ are the thorn, thorn-prime, eth \& eth-bar operators in the GHP formalism \cite{Geroch1973}. For a spinor, $\Phi = (\varphi_\alpha, \bar{\xi}^{\dot{\alpha}})^T$, satisfying $\overbar{m}^a\nabla_a\Phi = 0$ on $S$, this simplifies to 
\begin{align}
    Q(\Phi) &= 4\int_S\Big(\rho|\varphi_o|^2 - \mu|\varphi_\iota|^2 - \rho|\xi_o|^2 + \mu|\xi_\iota|^2  + \mathrm{i}k\sqrt{2}\big(\varphi_o\xi_\iota - \xi_o\varphi_\iota - \overline{\varphi}_o\overline{\xi}_\iota + \overline{\xi}_o\overline{\varphi}_\iota\big)\Big)\mathrm{d}A.
    \label{eq:qPhi}
\end{align}
Crucially, it was shown in R26 that there exist appropriate functional spaces in which one can solve the Dirac equation, $\gamma^I\nabla_I\Psi = 0$, subject to the boundary conditions, $\psi_o = \varphi_o$ and $\chi_\iota = \xi_\iota$ on $S$. Then,
\begin{align}
        Q(\Phi) 
        &= 4\int_S\Big(\sqrt{2}k|\xi_o - \chi_o + \mathrm{i}\overline{\varphi}_\iota - \mathrm{i}\overline{\psi}_\iota|^2 \nonumber \\
        &\,\,\,\,\,\,\,\,\,\,\,\,\,\,\,\,\,\,\,\,\, -(\mu + \sqrt{2}k)|\varphi_\iota - \psi_\iota|^2 - (\rho +\sqrt{2}k)|\xi_o - \chi_o|^2 \Big)\mathrm{d}A + Q(\Psi),
        \label{eq:qPhiNonNegative}
    \end{align}
where GHP boost invariance has been formally used to set $\mu = \rho$. Since $\Psi$ solves the Dirac equation and the dominant energy condition is assumed,
\begin{align}
        Q(\Psi) &= 2\int_{\Sigma}\left(\nabla_I(\Psi)^\dagger\nabla^I\Psi - 4\pi T^{0a}\overline{\Psi}\gamma_a\Psi\right)\mathrm{d}V \geq 0.
        \label{eq:qPsiSolvesDirac}
    \end{align}
Thus, under the assumption that $\mu = \rho < -\sqrt{2}k \iff \theta_l\theta_n < \frac{2\Lambda}{3} \iff H^aH_a > -\frac{4\Lambda}{3}$, it follows that $Q(\Phi) \geq 0$, or equivalently $Q^{AB}$ is non-negative definite. This is essential to showing $m(S)$ is well-defined. Equations \ref{eq:qPhiNonNegative} and \ref{eq:qPsiSolvesDirac} will be starting points for analysing the implications of $m(S) = 0$ later.

The other relevant matrix in the definition of $m(S)$ is $T^{AB}$. From R26,
\begin{align}
    T^{AB} &= (\Phi^A)^TC^{-1}\Phi^B = \varepsilon^{\alpha\beta}\varphi_\alpha^A\varphi_\beta^B - \varepsilon^{\dot{\alpha}\dot{\beta}}\bar{\xi}_{\dot{\alpha}}^A\bar{\xi}_{\dot{\beta}}^B = \sqrt{2}\left(\varphi_o^A\varphi_\iota^B - \varphi_o^B\varphi_\iota^A + \overline{\xi}_o^B\overline{\xi}_\iota^A - \overline{\xi}_o^A\overline{\xi}_\iota^B\right)
    \label{eq:tAB}
\end{align}
in terms of spinor quantities. A surface, $S$, is called generic in the $\Phi^A$ sense if and only if $\overbar{m}^a\nabla_a\Phi = 0$ has exactly four (complex) linearly independent solutions, $\{\Phi^A\}_{A = 1}^4$, and these solutions are pointwise linearly independent at least at one point of $S$. In this case, it was shown in R26 that $T^{AB}$ is invertible. An explanation of why this is a sensible definition of generic for topologically spherical $S$ is also provided in R26.

\subsection{Summary of new results}
The main purpose of this paper is to put constraints on the domain of dependence, $D(\Sigma)$, given $m(S) = 0$. Additionally, $m(S)$ is calculated on a cross-section of the Kerr-AdS event horizon. The results are as follows.
\begin{theorem}[Rigidity]
    $Q^{AB}$ is a singular matrix if and only if $D(\Sigma)$ is a Siklos wave. $m(S) = 0$ if and only if $D(\Sigma)$ is maximally symmetric.
\end{theorem}
The technical definition of a Siklos wave spacetime will be given later, but roughly, it can be interpreted as a gravitational wave propagating on an AdS background \cite{Podolsky1998}. In this sense, a Siklos wave is a $\Lambda < 0$ generalisation of a pp-wave. Note that since every negatively curved, maximally symmetric spacetime is isometric to AdS, maximal symmetry is a special case of a Siklos wave.

This theorem is proven by closely following the analogous $\Lambda = 0$ analysis for the Dougan-Mason quasilocal mass by Szabados \cite{Szabados1993}. The results are also somewhat analogous; Szabados finds $\mathbb{P}_{DM}^a(S) = 0 \iff D(\Sigma)$ is flat and null $\mathbb{P}^a_{DM}(S)$ implies $D(\Sigma)$ is a pp-wave. The difference is that $\mathbb{P}^a_{DM}(S)$ being null automatically implies $m_{DM}(S) = 0$, whereas $Q^{AB}$ being singular does not necessarily imply $m(S) = 0$.

Finally, the quasilocal mass is calculated on cross-sections of the Kerr-AdS event horizon and it is shown $m(S)^2 < 0$ is possible given sufficiently fast rotation. This calculation follows Bergqvist's calculation of the Dougan-Mason quasilocal mass on the Kerr horizon \cite{Bergqvist1992}.

\subsection{Outline}
The paper begins in section \ref{sec:singularQ} by showing $Q^{AB}$ is singular if and only if $D(\Sigma)$ is a Siklos wave. Section \ref{sec:zeroMass} builds on that by showing $m(S) = 0$ if and only if $D(\Sigma)$ is maximally symmetric. Then, Section \ref{sec:kerrAdSHorizon} calculates $m(S)$ on cross-sections of the Kerr-AdS horizon\footnote{This section is essentially a reproduction of a previously unpublished result from my recent PhD thesis \cite{Rallabhandi2026b}.}. Finally, appendix \ref{sec:identities} collects a long list of frequently used identities for two-component spinors\footnote{This supersedes appendix B of R26.}.

\subsection{Conventions}
The conventions used are explained in great detail in appendix A of R26. They largely follow \cite{Buchbinder1998}. Some of the main points are as follows. 

A mostly plus metric signature is used. $a, b, \cdots$ are vierbein indices running $0, 1, 2, 3$ while $I, J, \cdots$ are vierbein indices running $1, 2, 3$.

Two-component spinor indices run $1, 2$ and are denoted $\alpha, \beta$ or $\dot{\alpha}, \dot{\beta}$ depending on which representation they're in. These indices are raised and lowered from the left using $\varepsilon_{12} = -1$ and $\varepsilon^{12} = 1$. Vector indices are converted to spinor indices by $V_{\alpha\dot{\alpha}} = (\sigma_a)_{\alpha\dot{\alpha}}V^a$, where $(\sigma_a) \equiv (I, \sigma_1, \sigma_2, \sigma_3)$ are the extended Pauli matrices.

Expressions for the twelve NP coefficients in terms of the spinor dyad and spinor decompostions of the Riemann tensor are given as part of appendix \ref{sec:identities}.

\section{\texorpdfstring{Singular $Q^{AB}$}{}}
\label{sec:singularQ}
In this section suppose $Q^{AB}$ is a singular matrix. This is somewhat analogous to null, but non-zero, $\mathbb{P}^a_{DM}(S)$ in the Dougan-Mason definition. The proofs begin with the ideas in \cite{Reall2024, Yip1987} to find the form of the Riemann tensor. Then, it will be shown $D(\Sigma)$ must necessarily be a Siklos wave following the ideas of \cite{Szabados1993}, which studies the Dougan-Mason quasilocal mass.
\begin{definition}[Siklos wave]
    A spacetime is called a Siklos wave if and only if it admits a non-zero solution to
    \begin{align}
        D_{\beta\dot{\beta}}\psi_\alpha + 2\mathrm{i}k\varepsilon_{\alpha\beta}\overline{\psi}_{\dot{\beta}}.
        \label{eq:siklosDefining}
    \end{align}
\end{definition}
It can be shown \cite{Siklos1985, Podolsky1998} that Siklos wave metrics can always be written in the form,
\begin{align}
    g &= \frac{1}{4k^2x^2}\left(H(u, x, y)\mathrm{d}u\otimes\mathrm{d}u - \mathrm{d}u\otimes\mathrm{d}v - \mathrm{d}v\otimes\mathrm{d}u + \mathrm{d}x\otimes\mathrm{d}x + \mathrm{d}y\otimes\mathrm{d}y\right).
    \label{eq:siklos}
\end{align}
The energy-momentum tensor is
\begin{align}
    T_{ab} &= \frac{1}{8\pi}\left(R_{ab} - \frac{1}{2}Rg_{ab} + \Lambda g_{ab}\right) = -\frac{1}{16\pi}\left(\frac{\partial^2H}{\partial x^2} + \frac{\partial^2H}{\partial y^2} - \frac{2}{x}\frac{\partial H}{\partial x}\right)\mathrm{d}u\otimes\mathrm{d}u
\end{align}
and the Weyl tensor is type-N or type-O. In the type-N case, the Weyl tensor is generated by the same two-component spinor as the null vector, $\partial_v$. The metric is conformally flat if and only if
\begin{align}
    \frac{\partial^2H}{\partial x\partial y} = 0 \,\,\,\mathrm{and}\,\,\,\frac{\partial^2H}{\partial x^2} = \frac{\partial^2H}{\partial y^2}.
\end{align}
Siklos waves can be interpreted as gravitational waves propagating on an AdS background \cite{Podolsky1998}.

Siklos wave metrics have a non-trivial solution to $\nabla_a\varepsilon_k = 0$ since 
\begin{align}
    \nabla_{\beta\dot{\beta}}\begin{bmatrix}
        \psi_\alpha \\
        \bar{\chi}^{\dot{\alpha}}
    \end{bmatrix}
    &= D_{\beta\dot{\beta}}\begin{bmatrix}
        \psi_\alpha \\
        \bar{\chi}^{\dot{\alpha}}
    \end{bmatrix} + \mathrm{i}k(\sigma^a)_{\beta\dot{\beta}}\begin{bmatrix}
        0 & (\sigma_a)_{\alpha\dot{\alpha}} \\
        (\tilde{\sigma}_a)^{\dot{\alpha}\alpha} & 0
    \end{bmatrix}\begin{bmatrix}
        \psi_\alpha \\
        \bar{\chi}^{\dot{\alpha}}
    \end{bmatrix} = \begin{bmatrix}
        D_{\beta\dot{\beta}}\psi_\alpha + 2\mathrm{i}k\varepsilon_{\alpha\beta}\bar{\chi}_{\dot{\beta}} \\
        D_{\beta\dot{\beta}}\bar{\chi}^{\dot{\alpha}} - 2\mathrm{i}k\delta\indices{^{\dot{\alpha}}_{\dot{\beta}}}\psi_\beta
    \end{bmatrix}
    \label{eq:nablaPsi}
\end{align}
implies that $\varepsilon_k = (\psi_\alpha, \overline{\psi}^{\dot{\alpha}})^T$ solves $\nabla_a\varepsilon_k = 0$.

\begin{figure}
    \centering
    \includegraphics[width=0.5\linewidth]{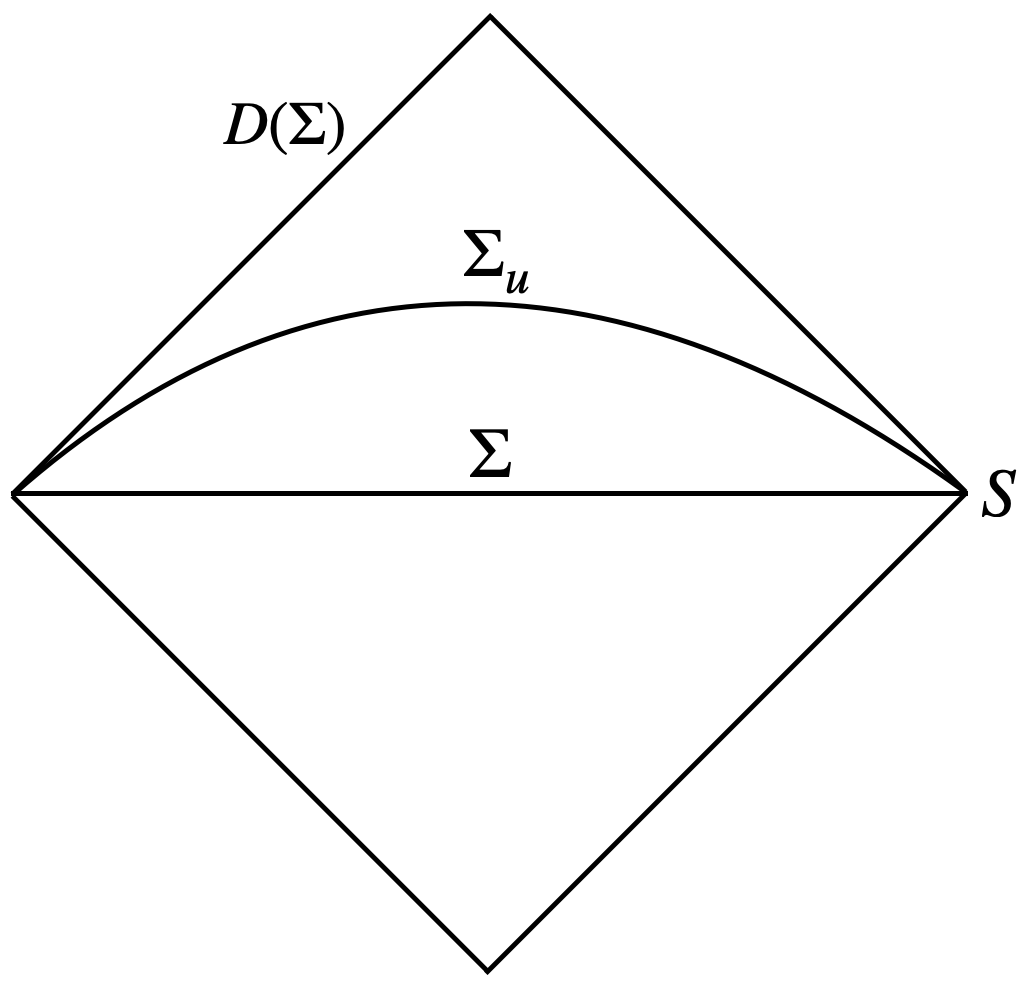}
    \caption{The domain of dependence, $D(\Sigma)$, of $\Sigma$, the surface bounded by $S$. $D(\Sigma)$ can be foliated by a one-parameter family of spacelike surfaces, $\Sigma_u$, deforming $\Sigma$.}
    \label{fig:DoDDiagram}
\end{figure}

$\Sigma$ is defined as a three-dimensional, spacelike fill-in for $S$. However, this does not uniquely define $\Sigma$. For example, one could imagine pushing parts of $\Sigma$ towards the future or past. In a Penrose diagram, this could be done as long as the perturbed surface doesn't angle more than $\pm 45^\circ$. Thus, one could foliate $D(\Sigma)$ by a one-parameter family of 3D, spacelike surfaces, $\Sigma_u$, as depicted in figure \ref{fig:DoDDiagram}.
Each one of these $\Sigma_u$ is a perfectly valid choice for the original $\Sigma$. Hence, given coordinates, $x^i$, on $\Sigma$, choose $(u, x^i)$ as coordinates for $D(\Sigma)$. In results like equation \ref{eq:qPsiSolvesDirac}, $\Psi$ is strictly only defined on $\Sigma$. However, any results about quantities like $\nabla_I\Psi$ found on $\Sigma$ could equally well have been found on any of the $\Sigma_u$s. Therefore, this property can be used to extend the definition of $\Psi$ from $\Sigma$ to all of $D(\Sigma)$.

The main point of the rest of this section will be to try work out how the spinors defined on different $\Sigma_u$s fit together and prove that there exists a solution to equation \ref{eq:siklosDefining} throughout $D(\Sigma)$. Doing so will require a few auxiliary lemmas that feed in to the main theorems later.

The problem of extending similar spinorial results off $\Sigma$ into a 4D region also appears in the recent proofs of the third law of black hole mechanics for certain horizons \cite{Reall2024, McSharry2025, McSharry2026}. However, the proof technique used here is quite different due to the different end goal. In particular, in \cite{Reall2024, McSharry2025} it suffices to work with the ``Killing development" of $\Sigma$ as an auxiliary spacetime. On the other hand, one complication not present here, which is necessary there, is the inclusion of electromagnetic field terms in the connection, $\nabla_a$.

Extending results off $\Sigma$ also arises in the rigidity problem for positive energy theorems on non-compact $\Sigma$ with some prescribed asymptotics \cite{Hirsch2025a, Hirsch2025b, Hirsch2025}. In the asymptotically AdS case, when the analogue of $Q^{AB}$ has non-trivial nullspace, it is shown that Siklos waves can occur \cite{Hirsch2025}. However, they only arise in higher dimensions and the proofs in \cite{Hirsch2025} apply Killing developments and asymptotic properties liberally. Neither is available in the present setting.
\begin{lemma}
    If $T_{ab}$ satisfies the dominant energy condition and $T_{ab}V^b = 0$ for a future-directed, null vector, $V^a$, then $T_{ab} = fV_aV_b$ for some non-negative function, $f$.
    \label{thm:tRadiation}
\end{lemma}
\begin{proof}
    See the start of appendix B of \cite{Reall2024}.
\end{proof}
\begin{lemma}
    If a symmetric spinor, $\psi_{\alpha_1\cdots\alpha_n}$, satisfies $\psi_{\alpha_1\cdots\alpha_n}\chi^{\alpha_n} = 0$ for some non-zero spinor, $\chi^\alpha$, then $\psi_{\alpha_1\cdots\alpha_n} = f\chi_{\alpha_1}\cdots\chi_{\alpha_n}$ for some function, $f$.
    \label{thm:symmetricContraction}
\end{lemma}
\begin{proof}
    See proposition 3.5.26 of \cite{Penrose1984}.
\end{proof}
\begin{lemma}
    If $R = -48k^2$ and there exists a spinor, $\psi_\alpha$, such that\footnote{Note that $(\sigma_{ab})\indices{_\alpha^\beta}= -\frac{1}{4}((\sigma_a)_{\alpha\dot{\alpha}}(\tilde{\sigma}_b)^{\dot{\alpha}\beta} - (\sigma_b)_{\alpha\dot{\alpha}}(\tilde{\sigma}_a)^{\dot{\alpha}\beta})$ and $(\tilde{\sigma}_{ab})\indices{^{\dot{\alpha}}_{\dot{\beta}}} = -\frac{1}{4}((\tilde{\sigma}_a)^{\dot{\alpha}\alpha}(\sigma_b)_{\alpha\dot{\beta}} - (\tilde{\sigma}_b)^{\dot{\alpha}\alpha}(\sigma_a)_{\alpha\dot{\beta}})$.}
    \begin{align}
        0 &= E_{\alpha\beta\dot{\alpha}\dot{\beta}}\psi^\beta,\,\,\, 0 = E_{\alpha\beta\dot{\alpha}\dot{\beta}}\overline{\psi}^{\dot{\beta}} \,\,\,\mathrm{and} \\
        0 &= \left(\delta\indices{^c_a} + P^cP_a\right)\left(\delta\indices{^d_b} + P^dP_b\right)(R_{cdef} + 8k^2g_{ce}g_{df})(\sigma^{ef})_{\alpha\beta}\psi^\beta,
    \end{align}
    then the Weyl tensor is type N or type O with
    \begin{align}
        C_{\alpha\beta\gamma\delta} &= f\psi_\alpha\psi_\beta\psi_\gamma\psi_\delta
    \end{align}
    for some function, $f$.
    \label{thm:typeN}
\end{lemma}
The $k = 0$ version of this lemma was given in \cite{Yip1987}.
\begin{proof}
    The strategy will be to convert everything to two-component spinor indices and decompose the Riemann tensor into its irreducible components\footnote{See appendix \ref{sec:identities} for this decomposition.}. Hence,
    \begin{align}
        0 &= \frac{1}{2}(\sigma^a)_{\alpha\dot{\alpha}}(\sigma^b)_{\beta\dot{\beta}}(\sigma^{ef})_{\gamma\delta}\psi^\delta\big(R_{abef} + P^cP_aR_{cbef} + P^dP_bR_{adef} + 0 \nonumber \\
        &\,\,\,\,\,\,\,+ 8k^2g_{ae}g_{bf} + 8k^2P_eP_ag_{bf} + 8k^2P_fP_bg_{ae} + 8k^2P_eP_aP_fP_b\big) \\
        &= \psi^\delta\bigg(R_{\alpha\dot{\alpha}\beta\dot{\beta}\gamma\delta} - \frac{1}{2}P_{\alpha\dot{\alpha}}P^{\theta\dot{\theta}}R_{\theta\dot{\theta}\beta\dot{\beta}\gamma\delta} - \frac{1}{2}P_{\beta\dot{\beta}}P^{\theta\dot{\theta}}R_{\alpha\dot{\alpha}\theta\dot{\theta}\gamma\delta} \nonumber \\
        &\,\,\,\,\,\,\, + 4k^2(\sigma^a)_{\alpha\dot{\alpha}}(\sigma^b)_{\beta\dot{\beta}}(\sigma_{ab})_{\gamma\delta} + 4k^2P_{\alpha\dot{\alpha}}(\sigma_b)_{\beta\dot{\beta}}(\sigma^{ab})_{\gamma\delta}P_a + 4k^2P_{\beta\dot{\beta}}(\sigma_a)_{\alpha\dot{\alpha}}(\sigma^{ab})_{\gamma\delta}P_b + 0\bigg).
    \end{align}
    Consider this expression term by term.
    \begin{align}
        R_{\alpha\dot{\alpha}\beta\dot{\beta}\gamma\delta}\psi^\delta
        &= \left(\varepsilon_{\dot{\alpha}\dot{\beta}}C_{\alpha\beta\gamma\delta} - 4k^2\varepsilon_{\dot{\alpha}\dot{\beta}}(\varepsilon_{\alpha\gamma}\varepsilon_{\beta\delta} + \varepsilon_{\alpha\delta}\varepsilon_{\beta\gamma})\right)\psi^\delta.
    \end{align}
    $(\sigma^b)_{\alpha\dot{\alpha}}(\sigma_{ba})_{\beta\gamma} = \frac{1}{2}(\varepsilon_{\alpha\beta}(\sigma_a)_{\gamma\dot{\alpha}} + \varepsilon_{\alpha\gamma}(\sigma_a)_{\beta\dot{\alpha}})$ from appendix \ref{sec:identities} sorts out a few terms. Furthermore,
    \begin{align}
        (\sigma^a)_{\alpha\dot{\alpha}}(\sigma^b)_{\beta\dot{\beta}}(\sigma_{ab})_{\gamma\delta}
        &= \varepsilon_{\dot{\alpha}\dot{\beta}}(\varepsilon_{\alpha\gamma}\varepsilon_{\beta\delta} + \varepsilon_{\alpha\delta}\varepsilon_{\beta\gamma}).
    \end{align}
    Substituting back, one eventually finds
    \begin{align}
        0 &= \left(\varepsilon_{\dot{\alpha}\dot{\beta}}C_{\alpha\beta\gamma\delta} + \frac{1}{2}P_{\alpha\dot{\alpha}}P\indices{^\theta_{\dot{\beta}}}C_{\theta\beta\gamma\delta} - \frac{1}{2}P_{\beta\dot{\beta}}P\indices{^\theta_{\dot{\alpha}}}C_{\alpha\theta\gamma\delta}\right)\psi^\delta.
    \end{align}
    Contracting the dotted indices then gives
    \begin{align}
        0 &= \left(-2C_{\alpha\beta\gamma\delta} - \frac{1}{2}P_{\alpha\dot{\alpha}}P\indices{_\theta^{\dot{\alpha}}}C\indices{^\theta_\beta_\gamma_\delta} - \frac{1}{2}P_{\beta\dot{\alpha}}P\indices{_\theta^{\dot{\alpha}}}C\indices{^\theta_\alpha_\gamma_\delta}\right)\psi^\delta.
    \end{align}
    Since $P_{\alpha\dot{\alpha}}P\indices{_\theta^{\dot{\alpha}}}$ is antisymmetric, it follows that 
    \begin{align}
        P_{\alpha\dot{\alpha}}P\indices{_\theta^{\dot{\alpha}}} &= \frac{1}{2}\varepsilon_{\theta\alpha}P_{\phi\dot{\alpha}}P^{\phi\dot{\alpha}} = -\varepsilon_{\theta\alpha}P^aP_a = \varepsilon_{\theta\alpha}.
    \end{align}
    Therefore, the equation of interest reduces to
    \begin{align}
        0 &= \left(-2C_{\alpha\beta\gamma\delta} - \frac{1}{2}\varepsilon_{\theta\alpha}C\indices{^\theta_\beta_\gamma_\delta} - \frac{1}{2}\varepsilon_{\theta\beta}C\indices{^\theta_\alpha_\gamma_\delta}\right)\psi^\delta = -C_{\alpha\beta\gamma\delta}\psi^\delta.
    \end{align}
    Then, the conclusion follows from lemma \ref{thm:symmetricContraction}.
\end{proof}
\begin{lemma}
    \label{thm:riemannDetermined}
    If $\Psi = (\psi_\alpha, \bar{\chi}^{\dot{\alpha}})^T$ solves $\nabla_I\Psi = 0$ and $T^{0a}\Psi^\dagger\gamma_0\gamma_a\Psi = 0$ on $\Sigma$, then either the metric is maximally symmetric or $\chi_\alpha = f_1\psi_\alpha$, $R = -48k^2$, $E_{\alpha\beta\dot{\alpha}\dot{\beta}} = 4\pi f_2\psi_\alpha\psi_\beta\overline{\psi}_{\dot{\alpha}}\overline{\psi}_{\dot{\beta}}$ and $C_{\alpha\beta\gamma\delta} = f_3\psi_\alpha\psi_\beta\psi_\gamma\psi_\delta$ for some functions, $f_1$, $f_2$, $f_3$.
\end{lemma}
\begin{proof}
        In terms of the left-handed and right-handed components of $\Psi = (\psi_\alpha, \bar{\chi}^{\dot{\alpha}})^T$, define the future-directed null vectors, 
    \begin{align}
        V^a_\psi &= -\frac{1}{2}(\sigma^a)_{\alpha\dot{\alpha}}\psi^\alpha\overline{\psi}^{\dot{\alpha}}\,\,\,\mathrm{and}\,\,\,V^a_\chi = -\frac{1}{2}(\sigma^a)_{\alpha\dot{\alpha}}\chi^\alpha\bar{\chi}^{\dot{\alpha}}.
    \end{align}
    Then,
    \begin{align}
        \overline{\Psi}\gamma^a\Psi &= 2(V_\psi^a + V_\chi^a) \implies
        0 = T^{0a}\overline{\Psi}\gamma_a\Psi \iff P_aT\indices{^a_b}(V_\psi^b + V_\chi^b) = 0.
    \end{align}
    Since $P^a$ is timelike, this is only possible if $T\indices{^a_b}(V_\psi^b + V_\chi^b)$ is spacelike. However, since $V_\psi^a + V_\chi^a$ is future-directed and causal, the dominant energy condition says $-T\indices{^a_b}(V_\psi^b + V_\chi^b)$ is future-directed and causal. Therefore, it must be that $T\indices{^a_b}(V_\psi^b + V_\chi^b) = 0$. But, in $T\indices{^a_b}V_\psi^b = -T\indices{^a_b}V_\chi^b$, the dominant energy condition says the LHS is past-directed and causal while the RHS is future-directed and causal. This can only happen if actually $T\indices{^a_b}V_\psi^b = T\indices{^a_b}V_\chi^b = 0$. Then, lemma \ref{thm:tRadiation} says $T^{ab}$ is proportional to both $V^a_\psi V^b_\psi$ and $V^a_\chi V^b_\chi$. Since, both $V_\psi^a$ and $V_\chi^a$ are null\footnote{The following argument only applies if $T_{ab} \neq 0$. The $T_{ab} = 0$ case is explained in a later footnote.},
    \begin{align}
        0 = V^a_\chi V^b_\chi V_{\chi b} \implies 0 = V^a_\psi V^b_\psi V_{\chi b} \implies V^b_\psi V_{\chi b} = 0.
    \end{align}
    Hence, $V_\chi^a$ is proportional to $V_\psi^a$. But then
    \begin{align}
        0 &= \chi^\alpha\bar{\chi}^{\dot{\alpha}}\bar{\chi}_{\dot{\alpha}} \implies 0 = \psi^\alpha\overline{\psi}^{\dot{\alpha}}\bar{\chi}_{\dot{\alpha}} \implies \chi^\alpha = f_1\psi^\alpha
        \label{eq:chiPsiProportional}
    \end{align}
    for some function, $f_1$.

    Rename $V_\psi^a$ as simply $V^a$. Then $T_{ab} = f_2V_aV_b$ for some function, $f_2$, and the Einstein equation says
    \begin{align}
        &R = 4\Lambda,\,\,R_{ab} = \Lambda g_{ab} + 8\pi f_2V_aV_b\,\,\,\mathrm{and} \nonumber \\
        &E_{\alpha\beta\dot{\alpha}\dot{\beta}} = \frac{1}{2}(\sigma^a)_{\alpha\dot{\alpha}}(\sigma^b)_{\beta\dot{\beta}}\left(R_{ab} - \frac{1}{4}Rg_{ab}\right) = 4\pi f_2\psi_\alpha\psi_\beta\overline{\psi}_{\dot{\alpha}}\overline{\psi}_{\dot{\beta}}.
        \label{eq:traceFreeRicci}
    \end{align}
    Next, to get the Weyl part of the Riemann tensor, note the following integrability condition on $\nabla_I\Psi = 0$,
    \begin{align}
        0 &= -4[\nabla_I, \nabla_J]\Psi \\
        &= -4\left([D_I, D_J]\Psi + \mathrm{i}k\gamma_JD_I\Psi - \mathrm{i}k\gamma_ID_J\Psi + \mathrm{i}k\gamma_I\nabla_J\Psi - \mathrm{i}k\gamma_J\nabla_I\Psi\right) \\
        &= R_{abIJ}\gamma^{ab}\Psi - 4\mathrm{i}k\gamma_J(-\mathrm{i}k\gamma_I\Psi) + 4\mathrm{i}k\gamma_I(-\mathrm{i}k\gamma_J\Psi) + 0 - 0 \\
        &= (R_{ab IJ} + 8k^2g_{aI}g_{bJ})\gamma^{ab}\Psi \\
        &= 2\left(\delta\indices{^c_a} + P^cP_a\right)\left(\delta\indices{^d_b} + P^dP_b\right)(R_{cdef} + 8k^2g_{ce}g_{df})\begin{bmatrix}
            (\sigma^{ef})_{\alpha\beta}\psi^\beta \\
            (\tilde{\sigma}^{ef})^{\dot{\alpha}\dot{\beta}}\bar{\chi}_{\dot{\beta}}
        \end{bmatrix}.
        \label{eq:riemannProjection}
    \end{align}
    Since $\chi^\alpha = f_1\psi^\alpha$, by complex conjugate the bottom half gives the same information as the top half; namely, equations  \ref{eq:traceFreeRicci} and \ref{eq:riemannProjection} allow lemma \ref{thm:typeN} to be applied, leading to
    \begin{align}
        C_{\alpha\beta\gamma\delta} = f_3\psi_\alpha\psi_\beta\psi_\gamma\psi_\delta
        \label{eq:sdWeyl}
    \end{align}
    for some function, $f_3$. In summary, the Riemann tensor is fully determined in $D(\Sigma)$\footnote{When $T_{ab} = 0$, equation \ref{eq:chiPsiProportional} can no longer be derived in the way above. However, $T_{ab} = 0 \implies E_{\alpha\dot{\alpha}\beta\dot{\beta}} = 0$ by the Einstein equation. Hence, lemma \ref{thm:typeN} can be applied to both halves of equation \ref{eq:riemannProjection} independently. Therefore, $C_{\alpha\beta\gamma\delta}$ is proportional to both $\psi_\alpha\psi_\beta\psi_\gamma\psi_\delta$ and $\chi_\alpha\chi_\beta\chi_\gamma\chi_\delta$. This can only be true if $\chi^\alpha \propto \psi^\alpha$ or if $C_{\alpha\beta\gamma\delta} = 0$. The former case once again leads to equation \ref{eq:chiPsiProportional}, while in the latter case the Riemann tensor is maximally symmetric. In summary, $T_{ab} = 0$ leads to the same conclusions as $T_{ab} \neq 0$.}.
\end{proof}
\begin{theorem}
    $Q^{AB}$ is a singular matrix if and only if $D(\Sigma)$ is a Siklos wave spacetime.
    \label{thm:singularQAB}
\end{theorem}
\begin{proof}
    Let $v_A$ be a non-zero vector in the null space of $Q^{AB}$. Then, $\Phi = \sum_Av_A\Phi^A$ has $Q(\Phi) = 0$.

    Thus by equations \ref{eq:qPhiNonNegative} \& \ref{eq:qPsiSolvesDirac}, $\nabla_I\Psi = 0$ on $\Sigma$, $T^{0a}\Psi^\dagger\gamma_0\gamma_a\Psi = 0$ on $\Sigma$, $\psi_\iota|_S = \varphi_\iota$ and $\chi_o|_S = \xi_o$. Since $\psi_o|_S = \varphi_o$ and $\chi_\iota|_S = \xi_\iota$ already by construction, it follows that $\Psi|_S = \Phi$. Hence, $\overbar{m}^a\nabla_a\Psi = 0$ on $S$. Moreover, by lemma \ref{thm:riemannDetermined}, the Riemann tensor is fully determined on $D(\Sigma)$.

        To get to Siklos waves, the implications of $\nabla_I\Psi = 0$ need to be analysed much further. From equation \ref{eq:nablaPsi},
    \begin{align}
    \nabla_{\beta\dot{\beta}}\Psi
    &= \begin{bmatrix}
        D_{\beta\dot{\beta}}\psi_\alpha + 2\mathrm{i}k\varepsilon_{\alpha\beta}\bar{f}_1\overline{\psi}_{\dot{\beta}} \\
        D_{\beta\dot{\beta}}(\bar{f}_1\overline{\psi}^{\dot{\alpha}}) - 2\mathrm{i}k\delta\indices{^{\dot{\alpha}}_{\dot{\beta}}}\psi_\beta
    \end{bmatrix}.
    \label{eq:nablaPsif1}
\end{align}
Choose a new spinor dyad, say $\{A, B\}$ instead of $\{o, \iota\}$, such that 
\begin{align}
    B^\alpha A_\alpha = \sqrt{2}\,\,\,\mathrm{and}\,\,\,A^\alpha = f_4\psi^\alpha
\end{align}
for some function, $f_4$. Associate with $\{A, B\}$ a new NP tetrad, $\{L, N, M, \overline{M}\}$, by
\begin{align}
    &L^{\alpha\dot{\alpha}} = A^\alpha\bar{A}^{\dot{\alpha}}, \,\,\, N^{\alpha\dot{\alpha}} = B^\alpha\bar{B}^{\dot{\alpha}} \,\,\,\mathrm{and}\,\,\, M^{\alpha\dot{\alpha}} = B^\alpha\bar{A}^{\dot{\alpha}}.
\end{align}
In particular, this tetrad has
\begin{align}
    L^a = |f_4|^2V^a.
\end{align}
$f_4$ is then chosen so that $L^a$ has $1/\sqrt{2}$ component along $P^a$. Without loss of generality, this can be done while choosing $f_4 \in \mathbb{R}$. Then, it would be possible to choose a vierbein, $\{P, Q, X, Y\}$, such that
\begin{align}
    L^a &= \frac{1}{\sqrt{2}}(P^a + Q^a), \,\,\, N^a = \frac{1}{\sqrt{2}}(P^a - Q^a)\,\,\,\mathrm{and}\,\,\, M^a = \frac{1}{\sqrt{2}}(X^a - \mathrm{i}Y^a).
\end{align}
$\nabla_I\Psi = 0$ then translates to $(L^a - N^a)\nabla_a\Psi = M^a\nabla_a\Psi = \overline{M}^a\nabla_a\Psi = 0$.

Next, re-write each of these three equations in the GHP formalism using equation \ref{eq:nablaPsif1}. Unless otherwise mentioned, the GHP/NP constructs to follow are with respect to the $\{A, B\}$ dyad\footnote{Although $f_4 = \bar{f}_4$ by construction, $f_4$ \& $\bar{f}_4$ must still be treated as GHP types (0, 1) and $(1, 0)$ respectively. Hence, a term like $\eth f_4$ does not equal $\eth \bar{f}_4$.}. For any spinor, $\phi_\alpha$, let $a(\phi)$ and $b(\phi)$ be defined by
\begin{align}
    \phi_\alpha &= a(\phi)A_\alpha + b(\phi)B_\alpha.
\end{align}
For example, if $\{A, B\} = \{o, \iota\}$, then $a(\phi) = \phi_o$ and $b(\phi) = \phi_\iota$. First consider just the top half of equation \ref{eq:nablaPsif1}. After a slightly tedious, but ultimately straightforward calculation, one finds
\begin{align}
    A^\beta\bar{A}^{\dot{\beta}}\left(D_{\beta\dot{\beta}}\psi_\alpha + 2\mathrm{i}k\varepsilon_{\alpha\beta}\bar{f}_1\overline{\psi}_{\dot{\beta}}\right) &= -2\mathcal{P}\left(\frac{1}{f_4}\right)A_\alpha + \frac{2\bar{\kappa}}{f_4}B_\alpha,
    \label{eq:AAbar} \\
    B^\beta\bar{B}^{\dot{\beta}}\left(D_{\beta\dot{\beta}}\psi_\alpha + 2\mathrm{i}k\varepsilon_{\alpha\beta}\bar{f}_1\overline{\psi}_{\dot{\beta}}\right) &= -2\mathcal{P}^\prime\left(\frac{1}{f_4}\right)A_\alpha + \frac{2}{f_4}(\bar{\tau} + \sqrt{2}\mathrm{i}k\bar{f}_1)B_\alpha, 
    \label{eq:BBbar} \\
    B^\beta\bar{A}^{\dot{\beta}}\left(D_{\beta\dot{\beta}}\psi_\alpha + 2\mathrm{i}k\varepsilon_{\alpha\beta}\bar{f}_1\overline{\psi}_{\dot{\beta}}\right) &= -2\eth\left(\frac{1}{f_4}\right)A_\alpha + \frac{2\bar{\rho}}{f_4}B_\alpha \,\,\,\mathrm{and} \\
    A^\beta\bar{B}^{\dot{\beta}}\left(D_{\beta\dot{\beta}}\psi_\alpha + 2\mathrm{i}k\varepsilon_{\alpha\beta}\bar{f}_1\overline{\psi}_{\dot{\beta}}\right) &= -2\left(\bar{\eth}\left(\frac{1}{f_4}\right) - \frac{\sqrt{2}\mathrm{i}k\bar{f}_1}{f_4}\right)A_\alpha + \frac{2\bar{\sigma}}{f_4}B_\alpha.
\end{align}
Therefore, the top halves of $(L^a - N^a)\nabla_a\Psi = M^a\nabla_a\Psi = \overline{M}^a\nabla_a\Psi = 0$ imply\footnote{Note that $\rho = 0$ in the following equation doesn't contradict the $H^aH_a > -\frac{4\Lambda}{3}$ assumption in the definition of $m(S)$ because $\rho$ is now with respect to $\{A, B\}$, not $\{o, \iota\}$; only the latter dyad is adapted to $S$.}
\begin{align}
    \mathcal{P}f_4 = \mathcal{P}^\prime f_4, \,\,\,\bar{\kappa} = \bar{\tau} + \sqrt{2}\mathrm{i}k\bar{f_1},\,\,\,\eth f_4 = 0,\,\,\,\rho = 0,\,\,\,\bar{\eth}f_4 = -\sqrt{2}\mathrm{i}k\bar{f}_1f_4\,\,\,\mathrm{and}\,\,\,\sigma = 0.
    \label{eq:nablaITopHalf}
\end{align}
Noting that $f_1$ is GHP type-(0, 0), the bottom half of equation \ref{eq:nablaPsif1} similarly yields
\begin{align}
    A^\beta\bar{A}^{\dot{\beta}}\left(D_{\beta\dot{\beta}}(\bar{f}_1\overline{\psi}^{\dot{\alpha}}) - 2\mathrm{i}k\delta\indices{^{\dot{\alpha}}_{\dot{\beta}}}\psi_\beta\right) &= -2\mathcal{P}\left(\frac{\bar{f}_1}{\bar{f}_4}\right)\bar{A}^{\dot{\alpha}} + \frac{2\kappa\bar{f}_1}{f_4}\bar{B}^{\dot{\alpha}}, \\
    B^\beta\bar{B}^{\dot{\beta}}\left(D_{\beta\dot{\beta}}(\bar{f}_1\overline{\psi}^{\dot{\alpha}}) - 2\mathrm{i}k\delta\indices{^{\dot{\alpha}}_{\dot{\beta}}}\psi_\beta\right) &= -2\mathcal{P}^\prime\left(\frac{\bar{f}_1}{\bar{f}_4}\right)\bar{A}^{\dot{\alpha}} + \frac{2}{f_4}\left(\tau\bar{f}_1 - \sqrt{2}\mathrm{i}k\right)\bar{B}^{\dot{\alpha}}, \\
    B^\beta\bar{A}^{\dot{\beta}}\left(D_{\beta\dot{\beta}}(\bar{f}_1\overline{\psi}^{\dot{\alpha}}) - 2\mathrm{i}k\delta\indices{^{\dot{\alpha}}_{\dot{\beta}}}\psi_\beta\right) &= -2\left(\eth\left(\frac{\bar{f}_1}{\bar{f}_4}\right) + \frac{\sqrt{2}\mathrm{i}k}{f_4}\right)\bar{A}^{\dot{\alpha}} + \frac{2\sigma\bar{f}_1}{f_4}\bar{B}^{\dot{\alpha}} \,\,\,\mathrm{and} \\
    A^\beta\bar{B}^{\dot{\beta}}\left(D_{\beta\dot{\beta}}(\bar{f}_1\overline{\psi}^{\dot{\alpha}}) - 2\mathrm{i}k\delta\indices{^{\dot{\alpha}}_{\dot{\beta}}}\psi_\beta\right) &= -2\bar{\eth}\left(\frac{\bar{f}_1}{\bar{f}_4}\right)\bar{A}^{\dot{\alpha}} + \frac{2\rho\bar{f}_1}{f_4}\bar{B}^{\dot{\alpha}}.
\end{align}
Thus, in addition to the $\rho = \sigma = 0$ already established, this time $\nabla_I\Psi = 0$ says
\begin{align}
    \mathcal{P}(\bar{f}_1/\bar{f}_4) = \mathcal{P}^\prime(\bar{f}_1/\bar{f}_4),\,\,\,\kappa\bar{f}_1 = \tau\bar{f}_1 - \sqrt{2}\mathrm{i}k,\,\,\,\eth\left(\frac{\bar{f}_1}{\bar{f}_4}\right) = -\frac{\sqrt{2}\mathrm{i}k}{f_4}\,\,\,\mathrm{and}\,\,\,\bar{\eth}\left(\frac{\bar{f}_1}{\bar{f}_4}\right) = 0.
\end{align}
Compatibility with the conditions in equation \ref{eq:nablaITopHalf} therefore requires
\begin{align}
    (L^a - N^a)D_af_1 = M^aD_af_1 = \overline{M}^aD_af_1 = 0\,\,\,\mathrm{and}\,\,\,|f_1|^2 = 1.
\end{align}
In summary, $D_If_1 = 0$ and $|f_1|^2 = 1$, but the phase could evolve in the $P^a$ direction.

Hence, re-write $f_1 = \mathrm{e}^{\mathrm{i}f_5(u)}$ for some real function, $f_5$, and let $\psi^\prime_\alpha = \mathrm{e}^{\mathrm{i}f_5(u)/2}\psi_\alpha$. Then,
\begin{align}
    D_{\beta\dot{\beta}}\psi_\alpha + 2\mathrm{i}k\varepsilon_{\alpha\beta}\bar{f}_1\overline{\psi}_{\dot{\beta}} &= \mathrm{e}^{-\mathrm{i}f_5(u)/2}\left(D_{\beta\dot{\beta}}\psi_\alpha^\prime + 2\mathrm{i}k\varepsilon_{\alpha\beta}\bar{\psi}_{\dot{\beta}}^\prime\right) + \psi_\alpha^\prime D_{\beta\dot{\beta}}(\mathrm{e}^{-\mathrm{i}f_5(u)/2}).
\end{align}
$\nabla_I\Psi = 0$ now implies
\begin{align}
    t^{\alpha\dot{\alpha}}\left(D_{\beta\dot{\beta}}\psi_\alpha^\prime + 2\mathrm{i}k\varepsilon_{\alpha\beta}\bar{\psi}_{\dot{\beta}}^\prime\right) = 0
\end{align}
for any vector, $t^a$, tangent to $\Sigma$. One could now re-write all the curvature quantities in terms of $\psi^\prime_\alpha$ instead of $\psi_\alpha$. For example, this would mean $f_2^\prime = f_2$ and $f_3^\prime = \mathrm{e}^{-2\mathrm{i}f_5(u)}f_3$. Since $\psi^\prime_\alpha$ and $\psi_\alpha$ only differ by a phase, one could leave $f_4$ unchanged and define a new spinor dyad with $A^\prime_\alpha = f_4\psi^\prime_\alpha$. The net effect of all this is formally identically to placing primes everywhere and setting $f_1^\prime = 1$ without compromising any of the required conditions or assuming anything extra. For simplicity, the primes can now be dropped henceforth. 

In summary, this leaves a spinor, $\psi_\alpha$, such that 
\begin{align}
    t^{\alpha\dot{\alpha}}\left(D_{\beta\dot{\beta}}\psi_\alpha + 2\mathrm{i}k\varepsilon_{\alpha\beta}\overline{\psi}_{\dot{\beta}}\right) = 0
\end{align}
for any vector, $t^a$, tangent to $\Sigma$, a spinor dyad, $\{A, B\}$, such that 
\begin{align}
    B^\alpha A_\alpha = \sqrt{2}\,\,\,\mathrm{\&}\,\,\,A^\alpha = f_4\psi^\alpha
\end{align}
for some real function, $f_4$,
\begin{align}
    &L^{\alpha\dot{\alpha}} = A^\alpha\bar{A}^{\dot{\alpha}}, \,\,\, N^{\alpha\dot{\alpha}} = B^\alpha\bar{B}^{\dot{\alpha}}, \,\,\, M^{\alpha\dot{\alpha}} = B^\alpha\bar{A}^{\dot{\alpha}} \,\,\,\mathrm{\&}\,\,\,L^a = |f_4|^2V^a,
\end{align}
and the dyad resulting in
\begin{align}
    \mathcal{P}f_4 = \mathcal{P}^\prime f_4, \,\,\,\bar{\kappa} = \bar{\tau} + \sqrt{2}\mathrm{i}k,\,\,\,\eth f_4 = 0,\,\,\,\rho = 0,\,\,\,\bar{\eth}f_4 = -\sqrt{2}\mathrm{i}kf_4\,\,\,\mathrm{\&}\,\,\,\sigma = 0.
    \label{eq:conditions}
\end{align}
The task now is to prove $\mathcal{P}f_4 = \kappa = 0$ so that $(L^{\alpha\dot{\alpha}} + N^{\alpha\dot{\alpha}})(D_{\beta\dot{\beta}}\psi_\alpha + 2\mathrm{i}k\varepsilon_{\alpha\beta}\overline{\psi}_{\dot{\beta}}) = 0$ by equations \ref{eq:AAbar}, \ref{eq:BBbar} and \ref{eq:conditions}. This completes all components to deduce $D_{\beta\dot{\beta}}\psi_\alpha + 2\mathrm{i}k\varepsilon_{\alpha\beta}\overline{\psi}_{\dot{\beta}} = 0$ throughout $D(\Sigma)$, which is the definition of $D(\Sigma)$ being a Siklos wave.

From \cite{Bargueno2023}, one of the contracted Bianchi identities in the GHP formalism is
\begin{align}
    &\delta\left(\Phi_{11} - \frac{1}{8}R\right) - D\Phi_{12} - \Delta\Phi_{01} + \bar{\delta}\Phi_{02} \nonumber \\
    &= \kappa\Phi_{22} - \bar{\nu}\Phi_{00} + \left(\bar{\tau} - \pi + 2\alpha - 2\bar{\beta}\right)\Phi_{02} - \sigma\Phi_{21} + \bar{\lambda}\Phi_{10} + 2\left(\tau - \bar{\pi}\right)\Phi_{11} \nonumber \\
    &\,\,\,\,\,\,\, - \left(2\rho + \bar{\rho} - 2\bar{\varepsilon}\right)\Phi_{12} + \left(2\bar{\mu} + \mu - 2\gamma\right)\Phi_{01}.
\end{align}
However, $A_\alpha \propto \psi_\alpha$ and equations \ref{eq:traceFreeRicci} \& \ref{eq:sdWeyl} imply that $\Psi_4$ is the only non-zero $\Psi_i$ and $\Phi_{22}$ is the only non-zero $\Phi_{ij}$. Combined with $R = -48k^2$ being a constant, the contracted Bianchi identity above reduces to $\kappa\Phi_{22} = 0$. Hence, $\kappa = 0$ or $\Phi_{22} = 0$.

Suppose $\Phi_{22} = 0$. Then, from \cite{Bargueno2023}, one of the Bianchi identities in the GHP formalism is
\begin{align}
    0 &= -\bar{\delta}\Psi_2 + D\Psi_3 + 2\lambda\Psi_1 - 3\pi\Psi_2 + 2(\varepsilon - \rho)\Psi_3 + \kappa\Psi_4 - D\Phi_{21} + \delta\Phi_{20} + 2(\bar{\rho} - \varepsilon)\Phi_{21} \nonumber \\
    &\,\,\,\,\,\,\, - 2\mu\Phi_{10} + 2\pi\Phi_{11} - \bar{\kappa}\Phi_{22} - (2\bar{\alpha} - 2\beta - \bar{\pi})\Phi_{20} - \frac{1}{12}\bar{\delta}R \\
    &= \kappa\Psi_4.
\end{align}
Therefore, $\kappa = 0$ or $\Psi_4 = 0$. If $\kappa \neq 0$, then $\Psi_4 = 0$. However, with $\Psi_4$ and $\Phi_{22}$ both zero as well now, $R_{abcd}$ just becomes maximally symmetric. A negatively curved, maximally symmetric metric is a special case of a Siklos wave and hence this case need not be pursued further.

Thus, suppose $\kappa = 0$ instead. This immediately implies $\tau = \sqrt{2}\mathrm{i}k$ and the following commutator from \cite{Geroch1973},
\begin{align}
    \mathcal{P}\mathcal{P}^\prime f_4 - \mathcal{P}^\prime\mathcal{P}f_4 &= (\bar{\tau} + \pi)\eth f_4 + (\tau + \bar{\pi})\bar{\eth}f_4 - (\bar{\tau}\bar{\pi} - \bar{\kappa}\bar{\nu} + \bar{\Psi}_2 + \Phi_{11} - R/24)f_4 = 0.
\end{align}
Therefore $\mathcal{P}\mathcal{P}f_4 - \mathcal{P}^\prime\mathcal{P}f_4 = \mathcal{P}\mathcal{P}^\prime f_4 - \mathcal{P}^\prime\mathcal{P}^\prime f_4 = 0$ too. Since $\mathcal{P}f_4$ is type-(1, 2) and $\mathcal{P}^\prime f_4$ is type-(-1, 0),
\begin{align}
    \mathcal{P}\mathcal{P}f_4 - \mathcal{P}^\prime\mathcal{P}f_4 &= D\mathcal{P}f_4 - \varepsilon\mathcal{P}f_4 - 2\bar{\varepsilon}\mathcal{P}f_4 - \left(\Delta\mathcal{P}f_4 - \gamma\mathcal{P}f_4 - 2\bar{\gamma}\mathcal{P}f_4\right) \,\,\,\mathrm{and} \\
    \mathcal{P}\mathcal{P}^\prime f_4 - \mathcal{P}^\prime\mathcal{P}^\prime f_4 &= D\mathcal{P}^\prime f_4 + \varepsilon\mathcal{P}^\prime f_4 - \left(\Delta\mathcal{P}^\prime f_4 + \gamma\mathcal{P}^\prime f_4\right)
\end{align}
Since both LHSs are zero and $\mathcal{P}f_4 = \mathcal{P}^\prime f_4$, it follows that $(\varepsilon + \bar{\varepsilon} - \gamma - \bar{\gamma})\mathcal{P}f_4 = 0$. If $\mathcal{P}f_4 = 0$, then from above the desired conclusion is reached already.

Therefore, suppose instead that $\varepsilon + \bar{\varepsilon} - \gamma - \bar{\gamma} = 0$. Then, one finds
\begin{align}
    0 &= \mathcal{P}(|f_4|^2) - \mathcal{P}^\prime(|f_4|^2) = 2\sqrt{2}f_4Q^aD_af_4 \iff Q^aD_af_4 = 0.
\end{align}
Another commutator from \cite{Geroch1973} says that for a type-$(p, q)$ function, $f_{p, q}$,
\begin{align}
    \mathcal{P}\eth f_{p, q} - \eth\mathcal{P}f_{p, q} &= \bar{\rho}\eth f_{p, q} + \sigma\bar{\eth}f_{p, q} + \bar{\pi}\mathcal{P}f_{p, q} - \kappa\mathcal{P}^\prime f_{p, q} - p(-\mu\kappa + \gamma\sigma + \Psi_1)f_{p, q} \nonumber \\
    &\,\,\,\,\,\,\, - q(-\bar{\lambda}\bar{\kappa} + \bar{\rho}\bar{\pi} + \Phi_{01})f_{p, q} \\
    &= \bar{\pi}\mathcal{P}f_{p, q} \,\,\,\mathrm{in\,\,this\,\,case.}
\end{align}
By applying the GHP prime and conjugation operators it also follows that
\begin{align}
    \mathcal{P}^\prime\eth f_{p, q} - \eth\mathcal{P}^\prime f_{p, q} &= -\mu\eth f_{p, q} - \bar{\lambda}\bar{\eth}f_{p, q} - \tau\mathcal{P}^\prime f_{p, q} + \bar{\nu}\mathcal{P}f_{p, q} + q(-\bar{\rho}\bar{\nu} + \bar{\tau}\bar{\lambda} + \bar{\Psi}_3)f_{p, q} \nonumber \\
    &\,\,\,\,\,\,\, + p(-\sigma\nu + \mu\tau + \Phi_{12})f_{p, q} \\
    &= -\mu\eth f_{p, q} - \bar{\lambda}\bar{\eth}f_{p, q} - \sqrt{2}\mathrm{i}k\mathcal{P}^\prime f_{p, q} + \bar{\nu}\mathcal{P}f_{p, q} - \sqrt{2}\mathrm{i}kq\bar{\lambda}f_{p, q} + \sqrt{2}\mathrm{i}kp\mu f_{p, q}.
\end{align}
Applying these commutators to $f_4$ then yields 
\begin{align}
    \eth\mathcal{P}f_4 &= -\bar{\pi}\mathcal{P}f_4 \,\,\,\mathrm{and}\,\,\,
    \eth\mathcal{P}f_4 = -(\bar{\nu} - \sqrt{2}\mathrm{i}k)\mathcal{P}f_4.
\end{align}
Again, $\mathcal{P}f_4 = 0$ already gives the desired conclusion. Hence, if $\mathcal{P}f_4 \neq 0$, then it must be that $\pi = \nu + \sqrt{2}\mathrm{i}k$.

Next, consider the hypersurface orthogonality condition for $P^a$, i.e. $P_{[a}D_bP_{c]} = 0$. Applying the results above and standard NP results for the derivatives of the tetrad, one eventually finds
\begin{align}
    \sqrt{2}D_bP_c &= \delta\indices{^d_b}D_d(L_c + N_c) \\
    &= (-N_bD - L_b\Delta + M_b\bar{\delta} + \overbar{M}_b\delta)(L_c + N_c) \\
    &= -L_b((\gamma + \bar{\gamma})L_c - (\gamma + \bar{\gamma})N_c +(\nu + \sqrt{2}\mathrm{i}k)M_c + (\bar{\nu} - \sqrt{2}\mathrm{i}k)\overbar{M}_c) \nonumber \\
    &\,\,\,\,\,\,\, - N_b((\gamma + \bar{\gamma})L_c - (\gamma + \bar{\gamma})N_c + (\nu + \sqrt{2}\mathrm{i}k)M_c + (\bar{\nu} - \sqrt{2}\mathrm{i}k)\overbar{M}_c) \nonumber \\
    &\,\,\,\,\,\,\, + M_b((\alpha + \bar{\beta})L_c - (\alpha + \bar{\beta})N_c + \lambda M_c + \bar{\mu}\overbar{M}_c) \nonumber \\
    &\,\,\,\,\,\,\, + \overbar{M}_b((\bar{\alpha} + \beta)L_c - (\bar{\alpha} + \beta)N_c + \mu M_c + \bar{\lambda}\overbar{M}_c).
\end{align}
Anti-symmetrising then gives
\begin{align}
    \sqrt{2}D_{[b}P_{c]}
    &= 2(\gamma + \bar{\gamma})L_{[b}N_{c]} - (\alpha + \bar{\beta} + \nu + \sqrt{2}\mathrm{i}k)L_{[b}M_{c]} - (\bar{\alpha} + \beta + \bar{\nu} - \sqrt{2}\mathrm{i}k)L_{[b}\overbar{M}_{c]} \nonumber \\
    &\,\,\,\,\,\,\, + (\alpha + \bar{\beta} - \nu - \sqrt{2}\mathrm{i}k)N_{[b}M_{c]} + (\bar{\alpha} + \beta - \bar{\nu} + \sqrt{2}\mathrm{i}k)N_{[b}\overbar{M}_{c]} + (\bar{\mu} - \mu)M_{[b}\overbar{M}_{c]}
\end{align}
and consequently
\begin{align}
    2P_{[a}D_bP_{c]}
    &= \sqrt{2}(L_{[a} + N_{[a})D_bP_{c]} \\
    &= 2(\alpha + \bar{\beta})L_{[a}N_bM_{c]} + 2(\bar{\alpha} + \beta)L_{[a}N_b\overbar{M}_{c]} + (\bar{\mu} - \mu)(L_{[a}M_b\overbar{M}_{c]} + N_{[a}M_b\overbar{M}_{c]}).
\end{align}
Hence, hypersurface orthogonality requires
\begin{align}
    \alpha = -\bar{\beta}\,\,\,\mathrm{and}\,\,\,\mu = \bar{\mu}.
\end{align}
Then, $\eth f_4 = 0$ and $\bar{\eth}f_4 = -\sqrt{2}\mathrm{i}kf_4$ from earlier together imply
\begin{align}
    \bar{\alpha} = -\beta = \frac{\mathrm{i}k}{\sqrt{2}} \,\,\,\mathrm{and}\,\,\,M^\mu\partial_\mu f_4 = \bar{\alpha}f_4 = \frac{\mathrm{i}k}{\sqrt{2}}f_4.
\end{align} 

Next, consider $K_{ab}$, the extrinsic curvature of $\Sigma_u$ in $M$. Let
\begin{align}
    h_{ab} &= Q_aQ_b + M_a\overline{M}_b + \overline{M}_aM_b
\end{align}
be the intrinsic metric on $\Sigma_u$. Then, using
\begin{align}
    Q^bD_cQ_b = 0,\,\,Q^bV_b = \frac{1}{\sqrt{2}}(L^b - N^b)\frac{1}{f_4^2}L_b = \frac{1}{\sqrt{2}f_4^2}
\end{align}
and the properties of $f_4$ just deduced, the extrinsic curvature can be checked to satisfy
\begin{align}
    K_{ab}Q^b &= Q^bh\indices{^c_a}D_cP_b 
    = \sqrt{2}\mathrm{i}k(\overbar{M}_a - M_a) + \sqrt{2}f_4^2Q^bh\indices{^c_a}D_cV_b.
\end{align}
Consider the second term in more detail. From $D_{\beta\dot{\beta}}\psi_\alpha + 2\mathrm{i}k\varepsilon_{\alpha\beta}\overline{\psi}_{\dot{\beta}} = 0$ holding tangentially to $\Sigma_u$ and equations \ref{eq:AAbar} \& \ref{eq:BBbar} it follows that
\begin{align}
    D_a\psi_\alpha &= -\frac{1}{2}(\tilde{\sigma}_a)^{\dot{\beta}\beta}(D_{\beta\dot{\beta}}\psi_\alpha + 2\mathrm{i}k\varepsilon_{\alpha\beta}\overline{\psi}_{\dot{\beta}} - 2\mathrm{i}k\varepsilon_{\alpha\beta}\overline{\psi}_{\dot{\beta}}) \\
    &= -\frac{1}{2}(\tilde{\sigma}_b)^{\dot{\beta}\beta}(h\indices{^b_a} - P^bP_a)(D_{\beta\dot{\beta}}\psi_\alpha + 2\mathrm{i}k\varepsilon_{\alpha\beta}\overline{\psi}_{\dot{\beta}}) - \mathrm{i}k(\sigma_a)_{\alpha\dot{\alpha}}\overline{\psi}^{\dot{\alpha}} \\
    &= -\sqrt{2}P_a\mathcal{P}(1/f_4)A_\alpha - \mathrm{i}k(\sigma_a)_{\alpha\dot{\alpha}}\overline{\psi}^{\dot{\alpha}}.
\end{align}
Then, the derivative of $V_a$ can be expanded to get
\begin{align}
    D_aV_b &= -\frac{1}{2}(\tilde{\sigma}_b)^{\dot{\alpha}\alpha}D_a(\psi_\alpha\overline{\psi}_{\dot{\alpha}}) \\
    &= -\frac{2\sqrt{2}}{f_4}P_a\left(\mathcal{P}\left(\frac{1}{f_4}\right) + \mathcal{P}\left(\frac{1}{\bar{f}_4}\right)\right)L_b - \frac{\mathrm{i}k}{2}\varepsilon^{\alpha\beta}(\sigma_a)_{\alpha\dot{\beta}}(\sigma_b)_{\beta\dot{\alpha}}\overline{\psi}^{\dot{\alpha}}\overline{\psi}^{\dot{\beta}} \nonumber \\
    &\,\,\,\,\,\,\, + \frac{\mathrm{i}k}{2}\varepsilon^{\dot{\alpha}\dot{\beta}}(\sigma_a)_{\beta\dot{\alpha}}(\sigma_b)_{\alpha\dot{\beta}}\psi^\alpha\psi^\beta. 
\end{align}
Note that $\varepsilon^{\alpha\beta}$ can be written in terms of the spinor dyad as
\begin{align}
    \varepsilon^{\alpha\beta} &= \frac{1}{\sqrt{2}}(A^\alpha B^\beta - A^\beta B^\alpha).
\end{align}
Therefore, the expression above simplifies to
\begin{align}
    D_aV_b &= -\frac{2\sqrt{2}}{f_4}P_a\left(\mathcal{P}\left(\frac{1}{f_4}\right) + \mathcal{P}\left(\frac{1}{\bar{f}_4}\right)\right)L_b - \frac{\sqrt{2}\mathrm{i}k}{f_4^2}(L_aM_b - M_aL_b - L_a\overbar{M}_b + \overbar{M}_aL_b).
\end{align}
Substituting back and using $h\indices{^a_b}P^b = 0$, this lengthy calculation finally yields
\begin{align}
    K_{ab}Q^b = 0.
\end{align}

This applies for any foliation, $\Sigma_u$, given the $\mathcal{P}f_4 \neq 0$ assumption made earlier. However, by perturbing each $\Sigma_u$ if necessary, it is always possible to find a foliation where $K_{IJ}$ is invertible almost everywhere. Therefore $K_{ab}Q^b = 0$ is in fact a contradiction and $\mathcal{P}f_4 = 0$. As explained, $\kappa = 0$ and equations \ref{eq:AAbar} \& \ref{eq:BBbar} now imply $D_{\beta\dot{\beta}}\psi_\alpha + 2\mathrm{i}k\varepsilon_{\alpha\beta}\overline{\psi}_{\dot{\beta}} = 0$ throughout $D(\Sigma)$, which is the defining condition for $D(\Sigma)$ to be a Siklos wave spacetime.

Conversely, every Siklos wave has singular $Q^{AB}$ since the Lichnerowicz identity says
\begin{align}
    Q(\varepsilon) &= \int_\Sigma P_aD_b(\bar{\varepsilon}\gamma^{bac}\nabla_c\varepsilon - \nabla_c(\bar{\varepsilon})\gamma^{bac}\varepsilon)\mathrm{d}V
\end{align}
and Siklos waves have a non-trivial solution to $\nabla_a\varepsilon_k = 0$, namely $\varepsilon_k = (\psi_\alpha, \overline{\psi}^{\dot{\alpha}})^T$.
\end{proof}

\section{Zero mass}
\label{sec:zeroMass}
This section studies rigidity under $m(S) = 0$, which turns out to be a stronger condition than $Q^{AB}$ being a singular matrix.
\begin{theorem}
    Given a surface, $S$, generic in the $\Phi^A$ sense, $m(S) = 0$ if and only if $D(\Sigma)$ is maximally symmetric.
    \label{thm:zeroMass}
\end{theorem}
\begin{proof}
    $m(S) = 0 \implies \tr(QT^{-1}\overbar{Q}\overbar{T}^{-1}) = 0$, but it does not necessarily mean $Q^{AB} = 0$. From lemma 4.8 of R26,
    \begin{align}
        \tr(QT^{-1}\overbar{Q}\overbar{T}^{-1}) &= -\sum_{A,B}\lambda_A\lambda_B|v_{(A)}^\dagger T^{-1}\bar{v}_{(B)}|^2
    \end{align}
    where $\lambda_A$ are the eigenvalues of $Q$ and $v_{(A)}$ are the corresponding eigenvectors. $\lambda_A \geq 0 \,\,\forall A$ since $Q$ is non-negative definite hermitian. Suppose $\lambda_A > 0$ for all $A$. Therefore $v_{(A)}^\dagger T^{-1}\bar{v}_{(B)} = 0$ for all $A, B$. However, since $U_{AB} = v_{(B)A}$ is the unitary matrix that diagonalises $Q$,
    \begin{align}
        v_{(A)}^\dagger T^{-1}\bar{v}_{(B)} = 0 \iff (U^\dagger T^{-1}\overbar{U})_{AB} = 0,
    \end{align}
    which contradicts $T$ and $U$ being invertible. Therefore there exits $A$ such that $\lambda_A = 0$. Without loss of generality, suppose $A = 1$.

        Next, suppose $\lambda_2, \lambda_3, \lambda_4 > 0$. Then, by the same computation as above, $m(S) = 0$ requires $v_{(A)}^\dagger T^{-1}\bar{v}_{(B)} = 0$ for $A, B \in \{2, 3, 4\}$. Therefore
    \begin{align}
        U^\dagger T^{-1}\overbar{U} = \begin{bmatrix}
            0 & \mathfrak{a} & \mathfrak{b} & \mathfrak{c} \\
            -\mathfrak{a} & 0 & 0 & 0 \\
            -\mathfrak{b} & 0 & 0 & 0 \\
            -\mathfrak{c} & 0 & 0 & 0 
        \end{bmatrix}
    \end{align}
    for some $\mathfrak{a}$, $\mathfrak{b}$ and $\mathfrak{c}$. However, this matrix is still singular, again contradicting $T$ and $U$ being invertible. Thus, one of $\lambda_2$, $\lambda_3$ and $\lambda_4$ must also be zero and without loss of generality it can be taken to be $\lambda_2$.
    
    By equations \ref{eq:qPhiNonNegative} \& \ref{eq:qPsiSolvesDirac}, for each $\Phi$ with $Q(\Phi) = 0$, $\nabla_I\Psi = 0$ on $\Sigma$, $T^{0a}\Psi^\dagger\gamma_0\gamma_a\Psi = 0$ on $\Sigma$, $\psi_\iota|_S = \varphi_\iota$ and $\chi_o|_S = \xi_o$. Since $\psi_o|_S = \varphi_o$ and $\chi_\iota|_S = \xi_\iota$ already by construction, it follows that $\Psi|_S = \Phi$. Hence, $\overbar{m}^a\nabla_a\Psi = 0$ on $S$.

    Apply this to $\sum_Av_{(1)A}\Phi^A$ and $\sum_Av_{(2)A}\Phi^A$ and denote the associated $\Psi$ as $\Psi_1 = (\psi_\alpha, \bar{\chi}^{\dot{\alpha}})^T$ and $\Psi_2 = (\phi_\alpha, \bar{\zeta}^{\dot{\alpha}})^T$. By lemma \ref{thm:riemannDetermined}, $\chi_\alpha = f_1\psi_\alpha$ and $\zeta_\alpha = f_5\phi_\alpha$ for some functions, $f_1$ and $f_5$. Furthermore,
    \begin{align}
        R &= -48k^2, \\
        E_{\alpha\beta\dot{\alpha}\dot{\beta}} &= 4\pi f_2\psi_\alpha\psi_\beta\overline{\psi}_{\dot{\alpha}}\overline{\psi}_{\dot{\beta}} = 4\pi f_6\phi_\alpha\phi_\beta\bar{\phi}_{\dot{\alpha}}\bar{\phi}_{\dot{\beta}} \,\,\, \mathrm{and} \\
        C_{\alpha\beta\gamma\delta} &= f_3\psi_\alpha\psi_\beta\psi_\gamma\psi_\delta = f_7\phi_\alpha\phi_\beta\phi_\gamma\phi_\delta
    \end{align}
    for some functions, $f_2$, $f_3$, $f_6$, $f_7$.
    
    If $E_{\alpha\beta\dot{\alpha}\dot{\beta}}$ and $C_{\alpha\beta\gamma\delta}$ are both zero, then the metric is maximally symmetric. Suppose this is not the case, for a contradiction. If $C_{\alpha\beta\gamma\delta} \neq 0$ at a point, then
    \begin{align}
        0 &= f_3\psi_\alpha\psi_\beta\psi_\gamma\psi_\delta\psi^\delta =  C_{\alpha\beta\gamma\delta}\psi^\delta = f_7\phi_\alpha\phi_\beta\phi_\gamma\phi_\delta\psi^\delta
    \end{align}
    implies $\phi_\delta\psi^\delta = 0$, i.e. $\phi_\alpha = f_8\psi_\alpha$ for some function, $f_8$. Similarly, if $E_{\alpha\beta\dot{\alpha}\dot{\beta}} \neq 0$ at a point, then $0 = E_{\alpha\beta\dot{\alpha}\dot{\beta}}\psi^\beta$ once again gives $\phi_\alpha = f_8\psi_\alpha$.
    
    Therefore applying equation \ref{eq:nablaPsi} implies
    \begin{align}
        \nabla_{\beta\dot{\beta}}\Psi_2 &= \nabla_{\beta\dot{\beta}}\begin{bmatrix}
            f_8\psi_\alpha \\
            \bar{f}_8\bar{f}_5\overline{\psi}^{\dot{\alpha}}
        \end{bmatrix} \\
        &= \begin{bmatrix}
            D_{\beta\dot{\beta}}(f_8\psi_\alpha) + 2\mathrm{i}k\varepsilon_{\alpha\beta}\bar{f}_8\bar{f}_5\overline{\psi}_{\dot{\beta}} \\
            D_{\beta\dot{\beta}}(\bar{f}_8\bar{f}_5\overline{\psi}^{\dot{\alpha}}) - 2\mathrm{i}kf_8\delta\indices{^{\dot{\alpha}}_{\dot{\beta}}}\psi_\beta
        \end{bmatrix} \\
        &= \begin{bmatrix}
            f_8(D_{\beta\dot{\beta}}\psi_\alpha + 2\mathrm{i}k\varepsilon_{\alpha\beta}\bar{f}_1\overline{\psi}_{\dot{\beta}}) \\
            \bar{f_8}(D_{\beta\dot{\beta}}(\bar{f}_1\overline{\psi}^{\dot{\alpha}}) - 2\mathrm{i}k\delta\indices{^{\dot{\alpha}}_{\dot{\beta}}}\psi_\beta)
        \end{bmatrix} \nonumber \\
        &\,\,\,\,\,\,\, + \begin{bmatrix}
            D_{\beta\dot{\beta}}(f_8)\psi_\alpha + 2\mathrm{i}k\varepsilon_{\alpha\beta}(\bar{f}_8\bar{f}_5 - f_8\bar{f}_1)\overline{\psi}_{\dot{\beta}} \\
            D_{\beta\dot{\beta}}(\bar{f}_8)\bar{f}_5\overline{\psi}^{\dot{\alpha}} + \bar{f}_8D_{\beta\dot{\beta}}((\bar{f}_5 - \bar{f}_1)\overline{\psi}^{\dot{\alpha}})) - 2\mathrm{i}k(f_8 - \bar{f}_8)\delta\indices{^{\dot{\alpha}}_{\dot{\beta}}}\psi_\beta
        \end{bmatrix}.
        \label{eq:psi1Psi2}
    \end{align}
    In the proof of theorem \ref{thm:singularQAB} it has already been shown that $f_1$ must be constant on $\Sigma$, i.e. $D_If_1 = 0$. Indeed, the same logic can be applied to $\Psi_2$ to deduce $D_If_5 = 0$.

    Choose the same spinor dyad, $\{A, B\}$, and NP tetrad used to prove theorem \ref{thm:singularQAB}, i.e. 
    \begin{align}
        B^\alpha A_\alpha = \sqrt{2},\,\,\,A^\alpha = f_4\psi^\alpha, \,\,\,L^{\alpha\dot{\alpha}} = A^\alpha\bar{A}^{\dot{\alpha}}, \,\,\, N^{\alpha\dot{\alpha}} = B^\alpha\bar{B}^{\dot{\alpha}} \,\,\,\mathrm{and}\,\,\, M^{\alpha\dot{\alpha}} = B^\alpha\bar{A}^{\dot{\alpha}}
    \end{align}
    with $f_4 \in \mathbb{R}$ chosen such that a vierbein, $\{P, Q, X, Y\}$, adapted to $\Sigma$ has
\begin{align}
    L^a &= \frac{1}{\sqrt{2}}(P^a + Q^a), \,\,\, N^a = \frac{1}{\sqrt{2}}(P^a - Q^a)\,\,\,\mathrm{and}\,\,\, M^a = \frac{1}{\sqrt{2}}(X^a - \mathrm{i}Y^a).
\end{align}
$\nabla_I\Psi = 0$ then translates to $(L^a - N^a)\nabla_a\Psi = M^a\nabla_a\Psi = \overline{M}^a\nabla_a\Psi = 0$. With this dyad
    \begin{align}
        A^\beta\bar{A}^{\dot{\beta}}\left(D_{\beta\dot{\beta}}(f_8)\psi_\alpha + 2\mathrm{i}k\varepsilon_{\alpha\beta}(\bar{f}_8\bar{f}_5 - f_8\bar{f}_1)\overline{\psi}_{\dot{\beta}}\right) &= -\frac{2}{f_4}D(f_8)A_\alpha + 0 \,\,\,\mathrm{and} \\
        B^\beta\bar{B}^{\dot{\beta}}\left(D_{\beta\dot{\beta}}(f_8)\psi_\alpha + 2\mathrm{i}k\varepsilon_{\alpha\beta}(\bar{f}_8\bar{f}_5 - f_8\bar{f}_1)\overline{\psi}_{\dot{\beta}}\right) &= -\frac{2}{f_4}\Delta(f_8)A_\alpha + \frac{2\sqrt{2}\mathrm{i}k}{f_4}(\bar{f}_8\bar{f}_5 - f_8\bar{f}_1)B_\alpha.
    \end{align}
    Hence the top half of equation \ref{eq:psi1Psi2} implies
    \begin{align}
        0 &= (A^\beta\bar{A}^{\dot{\beta}} - B^\beta\bar{B}^{\dot{\beta}})\left(D_{\beta\dot{\beta}}(f_8)\psi_\alpha + 2\mathrm{i}k\varepsilon_{\alpha\beta}(\bar{f}_8\bar{f}_5 - f_8\bar{f}_1)\overline{\psi}_{\dot{\beta}}\right) \\
        &= -\frac{2}{f_4}(Df_8 - \Delta f_8)A_\alpha - \frac{2\sqrt{2}\mathrm{i}k}{f_4}(\bar{f}_8\bar{f}_5 - f_8\bar{f}_1)B_\alpha. 
    \end{align}
    Therefore $f_5 = f_1\bar{f}_8/f_8$ from the coefficient of $B_\alpha$, which means equation \ref{eq:psi1Psi2} reduces to 
    \begin{align}
        \nabla_{\beta\dot{\beta}}\Psi_2 &= \begin{bmatrix}
            f_8(D_{\beta\dot{\beta}}\psi_\alpha + 2\mathrm{i}k\varepsilon_{\alpha\beta}\bar{f}_1\overline{\psi}_{\dot{\beta}}) \\
            \bar{f_8}(D_{\beta\dot{\beta}}(\bar{f}_1\overline{\psi}^{\dot{\alpha}}) - 2\mathrm{i}k\delta\indices{^{\dot{\alpha}}_{\dot{\beta}}}\psi_\beta)
        \end{bmatrix} \nonumber \\
        &\,\,\,\,\,\,\, + \begin{bmatrix}
            D_{\beta\dot{\beta}}(f_8)\psi_\alpha \\
            D_{\beta\dot{\beta}}(\bar{f}_8)\bar{f}_5\overline{\psi}^{\dot{\alpha}} + \bar{f}_1(f_8-\bar{f}_8)D_{\beta\dot{\beta}}\overline{\psi}^{\dot{\alpha}} - 2\mathrm{i}k(f_8 - \bar{f}_8)\delta\indices{^{\dot{\alpha}}_{\dot{\beta}}}\psi_\beta
        \end{bmatrix}.
    \end{align}
    Now $\nabla_I\Psi_1 = \nabla_I\Psi_2 = 0$ applied to the top half implies $D_If_8 = 0$. Hence, $\Psi_2 = f_8\Psi_1$ for $f_8$ a constant on $\Sigma$.

    This contradicts the generic assumption because $\Psi_1$ and $\Psi_2$ coincide with $\sum_Av_{(1)A}\Phi^A$ and $\sum_Av_{(2)A}\Phi^A$ on $S$ and these are assumed to be pointwise linearly independent at least at one point in $S$. In conclusion, it must be that $R = -48k^2$, $E_{\alpha\beta\dot{\alpha}\dot{\beta}} = 0$ and $C_{\alpha\beta\gamma\delta} = 0$, meaning the metric is maximally symmetric. Since this applies on every 3D, spacelike surface with boundary, $S$, used to foliate $D(\Sigma)$, the metric is maximally symmetric throughout $D(\Sigma)$.

    The converse holds trivially since negatively curved, maximally symmetric spacetimes are locally isometric to AdS and hence $Q^{AB} = 0$ due to AdS having four linearly independent solutions to $\nabla_a\varepsilon_k = 0$.
\end{proof}

\section{Kerr-AdS horizon}
\label{sec:kerrAdSHorizon}
One of the key assumptions in the previous sections was that $S$ had $H^aH_a > -\frac{4\Lambda}{3}$. This assumption ultimately goes back to equation \ref{eq:qPhiNonNegative}, where it's required to show $Q(\Phi) \geq 0$, which in turn was essential in R26 for showing $m(S)$ was well-defined. In a vague sense, the assumption says that $S$ is slightly more curved than a sphere at infinity in AdS. However, some of the properties discussed in R26 - e.g. agreement with the Misner-Sharp mass in spherical symmetry - were shown to hold even when $H^aH_a < -\frac{4\Lambda}{3}$. Hence, it's natural to ask whether this assumption is purely technical - i.e. a deficiency of the proof technique - or whether it carries some physical significance.

To test this, in this section $m(S)^2 = -\frac{1}{256\pi^2}\tr(QT\overbar{Q}\overbar{T}^{-1})$ is calculated on a cross-section of the Kerr-AdS event horizon, where $H^aH_a = 0$. This calculation is analogous to the $\Lambda = 0$ calculation for the Dougan-Mason quasilocal mass in \cite{Bergqvist1992}. In Kerr coordinates, the Kerr-AdS metric is \cite{Carter1968}
\begin{align}
    g &= -\frac{\mathbb{\Delta}-\vartheta a^2\sin^2{\theta}}{\Sigma}\mathrm{d}v\otimes\mathrm{d}v + \mathrm{d}v\otimes\mathrm{d}r + \mathrm{d}r\otimes\mathrm{d}v + \frac{\Sigma}{\vartheta}\mathrm{d}\theta\otimes\mathrm{d}\theta \nonumber \\
    &\,\,\,\,\,\,\, + \frac{a\sin^2(\theta)(\mathbb{\Delta} - \vartheta(r^2+a^2))}{\Sigma\mathcal{Z}}(\mathrm{d}v\otimes\mathrm{d}\chi + \mathrm{d}\chi\otimes\mathrm{d}v) - \frac{a\sin^2(\theta)}{\mathcal{Z}}(\mathrm{d}r\otimes\mathrm{d}\chi + \mathrm{d}\chi\otimes\mathrm{d}r) \nonumber \\
    &\,\,\,\,\,\,\, + \frac{\sin^2(\theta)(\vartheta(r^2+a^2)^2 -\mathbb{\Delta}a^2\sin^2(\theta))}{\Sigma\mathcal{Z}^2}\mathrm{d}\chi\otimes\mathrm{d}\chi,
\end{align}
where $(\theta, \chi)$ are angular coordinates on a sphere, $a^2 < \frac{|\Lambda|}{3}$ is a constant rotation parameter and the various functions are
\begin{align}
    \mathbb{\Delta} &= (r^2 + a^2)\left(1 - \frac{\Lambda r^2}{3}\right) - 2Mr \,\,\,\mathrm{for\,\,a\,\,constant,\,\,} M,\,\,\,
    \Sigma = r^2 +a^2\cos^2(\theta), \nonumber \\
    \mathcal{Z} &= 1 + \frac{\Lambda a^2}{3} \,\,\,\mathrm{and} \,\,\,
    \vartheta = 1 + \frac{\Lambda a^2}{3}\cos^2(\theta).
\end{align}
The event horizon is the constant $r$ surface where $\mathbb{\Delta} = 0$. The most natural NP tetrad to use is the Kinnersley tetrad,
\begin{align}
    l_K &= 2(r^2+a^2)\partial_v + \mathbb{\Delta}\partial_r + 2\mathcal{Z}a\partial_\chi,\,\,\,
    n_K = -\frac{1}{2\Sigma}\partial_r \,\,\,\mathrm{and} \nonumber \\
    m_K &= \frac{1}{\sqrt{2\vartheta}(r + \mathrm{i}a\cos(\theta))}\left(\mathrm{i}a\sin(\theta)\partial_v + \vartheta\partial_\theta + \frac{\mathrm{i}\mathcal{Z}}{\sin(\theta)}\partial_\chi\right),
\end{align}
because $l_K$ and $n_K$ are the principal null vectors. In this tetrad, it can be checked that the relevant NP coefficients are
\begin{align}
    &\kappa = \lambda = \nu = \sigma = 0, \,\,\rho = -\frac{\mathbb{\Delta}}{r - \mathrm{i}a\cos(\theta)}, \,\,\mu = -\frac{1}{2\Sigma(r - \mathrm{i}a\cos(\theta))},\,\,\pi = \frac{\mathrm{i}a\sin(\theta)}{(r - \mathrm{i}a\cos(\theta))^2}\sqrt{\frac{\vartheta}{2}}, \nonumber \\
    &\varepsilon = \frac{1}{2}\frac{\mathrm{d}\mathbb{\Delta}}{\mathrm{d}r}, \,\,\alpha = \frac{r\cos(\theta)(\mathcal{Z} - 2\vartheta) + \mathrm{i}a(\sin^2(\theta) + \vartheta)}{2\sqrt{2\vartheta}(r - \mathrm{i}a\cos(\theta))^2\sin(\theta)}\,\,
    \mathrm{and}\,\,\beta = \frac{(2\vartheta - \mathcal{Z})\cot(\theta)}{2\sqrt{2\vartheta}(r + \mathrm{i}a\cos(\theta))}.
\end{align}
However, since $\mu$ and $\rho$ are not real, by Frobenius' theorem, this tetrad is not surface forming.

Finding the NP coefficients for a general surface-forming tetrad is very difficult for this spacetime. However, in this section the only surface that matters is $S_{v, r_0}$, i.e. a constant $v$ and $r$ surface where $r = r_0 \implies \mathbb{\Delta} = 0$. Therefore, $\mu$ and $\rho$ only need to be real on this one surface to guarantee the tetrad is admissible for the calculation. 

Following \cite{Bergqvist1992}, perform what Chandrasekhar defines as a ``type-I" tetrad transformation \cite{Chandrasekhar}. In particular, for a function, $F$,
\begin{align}
    l &= l_K, \,\,\,
    n = n_K + |F|^2l_K + \bar{F}m_K + F\overbar{m}_K \,\,\,\mathrm{and}\,\,\,
    m = m_K + Fl_K.
\end{align}
$m^a$ is tangent to $S_{v, r_0}$ if and only if $m^a \in \mathrm{span}(\{\partial_\theta, \partial_\chi\})$. Therefore, one must choose
\begin{align}
    F &= -\frac{\mathrm{i}a\sin(\theta)}{2\sqrt{2\vartheta}(r^2 + a^2)(r + \mathrm{i}a\cos(\theta))}.
\end{align}
Under this transformation the new NP coefficients (denoted with primes) are related to the old ones by \cite{Chandrasekhar}
\begin{align}
    \rho^\prime &= \rho + \kappa\bar{F}, \\
    \mu^\prime &= \mu + 2\beta\bar{F} + \pi F + 2\varepsilon|F|^2 + \kappa|F|^2\bar{F} + \sigma\bar{F}^2 + \delta\bar{F} + FD\bar{F}, \\
    \sigma^\prime &= \sigma + \kappa F, \\
    \lambda^\prime &= \lambda + (2\alpha + \pi)\bar{F} + (2\varepsilon + \rho)\bar{F}^2 + \kappa\bar{F}^3 + \bar{\delta}\bar{F} + \bar{F}D\bar{F}, \\
    \alpha^\prime &= \alpha + (\rho + \varepsilon)\bar{F} + \kappa\bar{F}^2 \,\,\,\mathrm{and} \\
    \beta^\prime &= \beta + \varepsilon F + \sigma\bar{F} + \kappa|F|^2.
\end{align}
Since $\mathbb{\Delta} = 0$ on the horizon and $\kappa = 0$, $\rho^\prime = 0$ on the horizon. Luckily, while $\mu^\prime$ is very complicated, when $\mathbb{\Delta} = 0$ it nonetheless turns out to be manifestly real\footnote{This section contains several long expressions such as this which are not insightful. If desired, they can still be found in the associated \textit{Mathematica} file, as explained in appendix \ref{sec:data}.}. Hence, $\{l, n, m, \overbar{m}\}$ is a valid tetrad for defining the quasilocal mass, $m(S_{v, r_0})$. 

Like $\rho^\prime$, $\sigma^\prime$ remains zero after the transformation. However, $\lambda^\prime$ is no longer zero. Hence, dropping primes from hereon, the $\overbar{m}^a\nabla_a\Phi = 0$ equations to solve are
\begin{align}
    0 &= \bar{\eth}\varphi_o + \mu\varphi_\iota - \mathrm{i}k\sqrt{2}\,\overline{\xi}_o, \\
    0 &= \bar{\eth}\overline{\xi}_\iota - \mathrm{i}k\sqrt{2}\,\varphi_\iota, \\
    0 &= \bar{\eth}\varphi_\iota \,\,\,\mathrm{and} \\
    0 &= \bar{\eth}\overline{\xi}_o + \lambda\overline{\xi}_\iota.
\end{align}
Conveniently, the third equation has only one variable. Therefore, one might hope to solve the third equation for $\varphi_\iota$, use that to solve the second equation for $\overline{\xi}_\iota$, use that to solve the fourth equation for $\overline{\xi}_o$ and then finally solve the first equation for $\varphi_0$. At each stage, the equation to solve is a first order linear PDE in one variable. Therefore, it is natural to look for solutions by separation of variables.

The simplest solution to $\bar{\eth}\varphi_\iota = 0$ is $\varphi_\iota = 0$. Hence, the next equation to solve is $\bar{\eth}\overline{\xi}_\iota = 0$. With the separated variable ansatz, 
\begin{align}
    \overline{\xi}_\iota &= \bar{B}_{\xi}(\theta)\tilde{\bar{B}}_{\xi}(\chi),
\end{align}
the PDE becomes
\begin{align}
    \frac{1}{\tilde{\bar{B}}_{\xi}(\chi)}\frac{\mathrm{d}\tilde{\bar{B}}_{\xi}(\chi)}{\mathrm{d}\chi} &= \frac{1}{\overbar{m}^3}\left(\alpha - \overbar{m}^2\frac{1}{\bar{B}_\xi(\theta)}\frac{\mathrm{d}\bar{B}_\xi(\theta)}{\mathrm{d}\theta}\right).
\end{align}
Since the LHS depends only on $\chi$ and the RHS depends only on $\theta$, both sides must be constants. The LHS is then immediately integrable, meaning
\begin{align}
    \overline{\xi}_\iota &= \bar{B}_\xi(\theta)\mathrm{e}^{\mathrm{i}s\chi}
\end{align}
for some constant, $s$. Then, the ODE for $\bar{B}_\xi(\theta)$ immediately integrates to
\begin{align}
    \bar{B}_\xi &= \mathrm{exp}\left(\int\frac{1}{\overbar{m}^2}(\alpha - \mathrm{i}s\overbar{m}^3)\mathrm{d}\theta\right).
\end{align}
It turns out there is a closed-form expression for the RHS; it schematically takes the form of $\sin^{-s-1/2}(\theta/2)\cos^{s-1/2}(\theta/2)$ multiplied by something manifestly regular.

However, since $\sin^{-s-1/2}(\theta/2)\cos^{s-1/2}(\theta/2)$ is not regular on the sphere for any value of $s$, it must be that in fact $\overline{\xi}_\iota = 0$ too.

Thus, the next equation becomes $\bar{\eth}\overline{\xi}_o = 0$. This time a separated variables ansatz implies
\begin{align}
    \overline{\xi}_o &= \bar{A}_\xi(\theta)\mathrm{e}^{\mathrm{i}s\chi}\,\,\,\mathrm{for}\,\,\, \bar{A}_\xi = \mathrm{exp}\left(-\int\frac{1}{\overbar{m}^2}(\alpha + \mathrm{i}s\overbar{m}^3)\mathrm{d}\theta\right).
\end{align}
This time the integral is $\sin^{1/2-s}(\theta/2)\cos^{1/2+s}(\theta/2)$ multiplied by something manifestly regular. Thus, $\bar{A}_\xi$ is regular across the sphere if and only if $s = \pm\frac{1}{2}$. A separated variable ansatz for the remaining variable, $\varphi_o$, is therefore
\begin{align}
    \varphi_o &= A_\varphi(\theta)\mathrm{e}^{\pm\mathrm{i}\chi/2}.
\end{align}
$\bar{\eth}\varphi_o - \mathrm{i}k\sqrt{2}\bar{\xi}_o = 0$ then reduces to a first order, linear ODE for $A_\varphi(\theta)$, which can immediately be solved using an integrating factor. In particular, 
\begin{align}
    &A_\varphi = \mathrm{i}k\sqrt{2}\,\mathrm{exp}\left(-\int\frac{1}{\overbar{m}^2}(\bar{\beta} + \mathrm{i}s\overbar{m}^3)\mathrm{d}\theta\right)\int\mathrm{exp}\left(\int\frac{1}{\overbar{m}^2}(\bar{\beta} + \mathrm{i}s\overbar{m}^3)\mathrm{d}\theta\right)\frac{1}{\overbar{m}^2}\bar{A}_\xi\,\mathrm{d}\theta \\
    &\mathrm{and}\,\,\,\mathrm{exp}\left(-\int\frac{1}{\overbar{m}^2}(\bar{\beta} + \mathrm{i}s\overbar{m}^3)\mathrm{d}\theta\right) \propto \frac{1}{\sin^{1/2+s}(\theta/2)\cos^{1/2-s}(\theta/2)}.
\end{align}
The bounds of the integral involving $\bar{A}_\xi$ must then be chosen so that the singularities in $\frac{1}{\sin(\theta/2)}$ and $\frac{1}{\cos(\theta/2)}$ respectively are canceled out. In summary, this process has found two solutions to $\overbar{m}^a\nabla_a\Phi = 0$ so far. They have
\begin{align}
    \varphi_\iota^1 &= \varphi_\iota^2 = \xi_\iota^1 = \xi^2_\iota = 0, \\
    \bar{\xi}_o^1 &= \mathrm{e}^{\mathrm{i}\chi/2}\bar{A}_\xi^1(\theta), \,\,\bar{\xi}_o^2 = \mathrm{e}^{-\mathrm{i}\chi/2}\bar{A}_\xi^2(\theta), \\
    \bar{A}_\xi^1 &= \mathrm{exp}\left(-\int\frac{1}{\overbar{m}^2}(\alpha + \mathrm{i}\overbar{m}^3/2)\mathrm{d}\theta\right), \\
    \bar{A}_\xi^2 &= \mathrm{exp}\left(-\int\frac{1}{\overbar{m}^2}(\alpha - \mathrm{i}\overbar{m}^3/2)\mathrm{d}\theta\right), \\
    \varphi_o^1 &= \mathrm{i}k\sqrt{2}\,\mathrm{exp}\left(-\int\frac{1}{\overbar{m}^2}\left(\bar{\beta} + \frac{\mathrm{i}\overbar{m}^3}{2}\right)\mathrm{d}\theta\right) \nonumber \\
    &\,\,\,\,\,\,\, \times\int_0^\theta\mathrm{exp}\left(\int\frac{1}{\overbar{m}^2(\theta^\prime)}\left(\bar{\beta}(\theta^\prime) + \frac{\mathrm{i}\overbar{m}^3(\theta^\prime)}{2}\right)\mathrm{d}\theta^\prime\right)\frac{1}{\overbar{m}^2(\theta^\prime)}\bar{A}_\xi^1(\theta^\prime)\,\mathrm{d}\theta^\prime\,\mathrm{e}^{\mathrm{i}\chi/2} \,\,\,\mathrm{and} \\
    \varphi_o^2 &= -\mathrm{i}k\sqrt{2}\,\mathrm{exp}\left(-\int\frac{1}{\overbar{m}^2}\left(\bar{\beta} - \frac{\mathrm{i}\overbar{m}^3}{2}\right)\mathrm{d}\theta\right) \nonumber \\
    &\,\,\,\,\,\,\, \times\int_\theta^\pi\mathrm{exp}\left(\int\frac{1}{\overbar{m}^2(\theta^\prime)}\left(\bar{\beta}(\theta^\prime) - \frac{\mathrm{i}\overbar{m}^3(\theta^\prime)}{2}\right)\mathrm{d}\theta^\prime\right)\frac{1}{\overbar{m}^2(\theta^\prime)}\bar{A}_\xi^2(\theta^\prime)\,\mathrm{d}\theta^\prime\,\mathrm{e}^{-\mathrm{i}\chi/2}.
\end{align}
It turns out the $\varphi_o$ integrals also have closed form expressions. In particular,
\begin{align}
    \mathrm{exp}\left(\int\frac{1}{\overbar{m}^2}\left(\bar{\beta} + \frac{\mathrm{i}\overbar{m}^3}{2}\right)\mathrm{d}\theta\right)\frac{\bar{A}_\xi^1(\theta)}{\overbar{m}^2(\theta)},\,\, \mathrm{exp}\left(\int\frac{1}{\overbar{m}^2}\left(\bar{\beta} - \frac{\mathrm{i}\overbar{m}^3}{2}\right)\mathrm{d}\theta\right)\frac{\bar{A}_\xi^2(\theta)}{\overbar{m}^2(\theta)} \propto \sin(\theta),
\end{align}
with the proportionality constant determined by the integration constant in the indefinite integral. Hence, with the appropriate choice of integration constants,
\begin{align}
    \varphi_o^1 &= 2\mathrm{i}k\sqrt{2}\,\mathrm{exp}\left(-\int\frac{1}{\overbar{m}^2}\left(\bar{\beta} + \frac{\mathrm{i}\overbar{m}^3}{2}\right)\mathrm{d}\theta\right)\sin^2(\theta/2)\mathrm{e}^{\mathrm{i}\chi/2} \,\,\,\mathrm{and} \\
    \varphi_o^2 &= 2\mathrm{i}k\sqrt{2}\,\mathrm{exp}\left(-\int\frac{1}{\overbar{m}^2}\left(\bar{\beta} - \frac{\mathrm{i}\overbar{m}^3}{2}\right)\mathrm{d}\theta\right)\cos^2(\theta/2)\mathrm{e}^{-\mathrm{i}\chi/2}.
\end{align}
Moreover, the removal of the $\frac{1}{\sin(\theta/2)}$ and $\frac{1}{\cos(\theta/2)}$ singularities is now manifest. 

\begin{figure}[t!]
    \centering
    \includegraphics[scale=0.6]{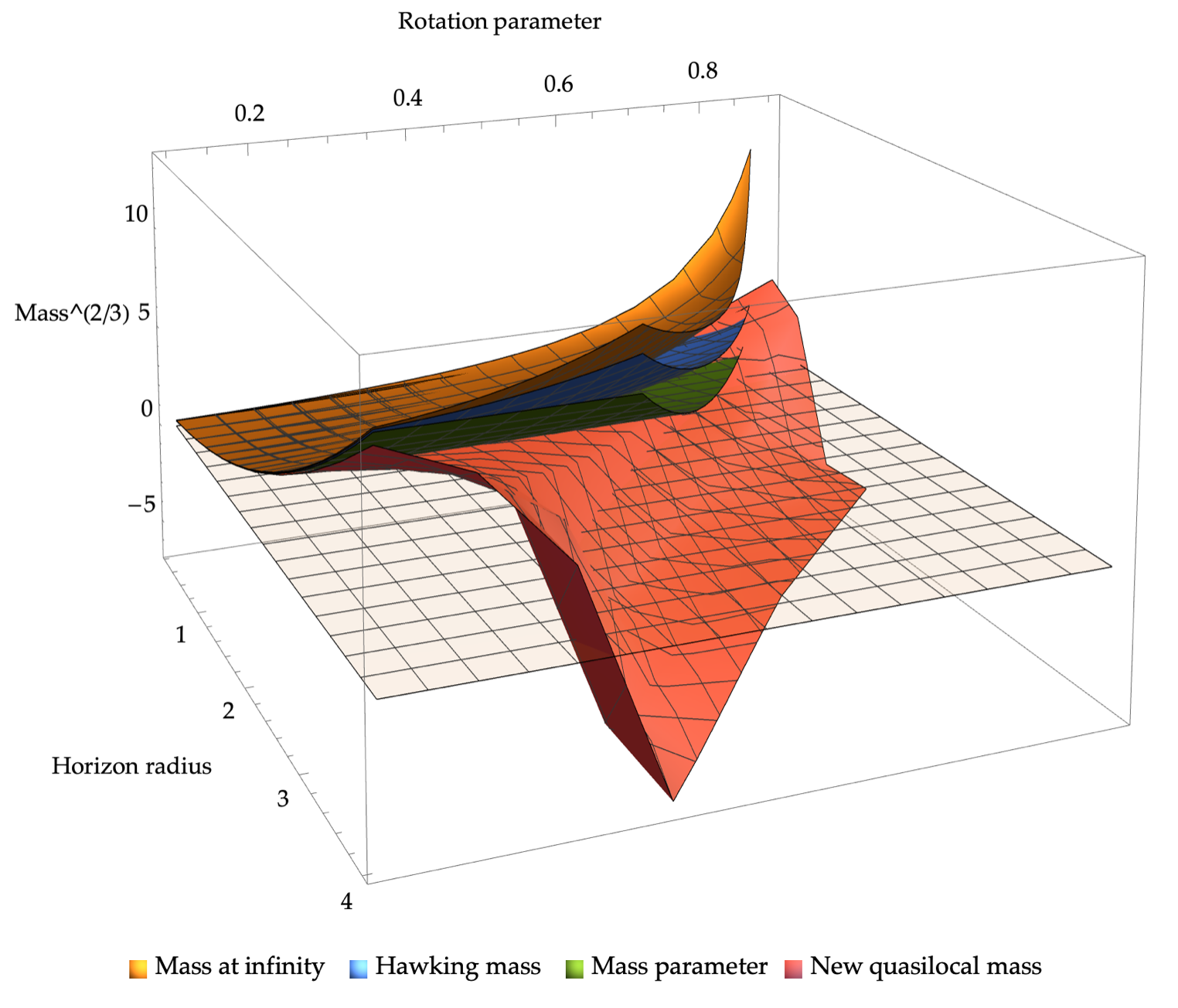}
    \caption{The new quasilocal mass defined in R26 is evaluated on the horizon of Kerr-AdS for various values of the horizon radius, $r_0$, and rotation parameter, $a$. Both parameters are in units where $\Lambda = -3$. Points where $r_0$ and $a$ are simultaneously large are not plotted for numerical stability reasons. For comparison, the mass at infinity, $m_\infty$, the Hawking mass, $m_H(S_{v, r_0})$ and the mass parameter, $M$, are also plotted. To avoid huge numbers on the vertical axis, instead of a quasilocal mass, $m_{\mathrm{QLM}}$, the vertical axis instead plots $(m_{\mathrm{QLM}}^2)^{1/3}$. This allows $m(S_{v, r_0})^2$ to be negative for the new quasilocal mass. The pink mesh is created by interpolating between the $m(S_{v, r_0})^{2/3}$ values for 118 evenly chosen points in the $(r_0, a)$ domain.}
    \label{fig:horizonMass}
\end{figure}

Next, suppose that $\varphi_\iota$ was not initially zero. Proceeding completely analogously, this time the separated variable solution is
\begin{align}
    &\varphi_\iota = B_\varphi(\theta)\mathrm{e}^{\mathrm{i}s\chi}\,\,\,\mathrm{for}\,\,\, B_\varphi = \mathrm{exp}\left(\int\frac{1}{\overbar{m}^2}(\bar{\beta} - \mathrm{i}s\overbar{m}^3)\mathrm{d}\theta\right), \\
    &\mathrm{exp}\left(\int\frac{1}{\overbar{m}^2}(\bar{\beta} - \mathrm{i}s\overbar{m}^3)\mathrm{d}\theta\right) \propto \sin^{1/2-s}(\theta/2)\cos^{1/2+s}(\theta/2)
\end{align}
and the proportionality function being manifestly regular. Therefore, $\varphi_\iota$ is regular if and only if $s = \pm\frac{1}{2}$. With this solution, separating variables and integrating the $\bar{\eth}\overline{\xi}_\iota$ equation yields
\begin{align}
    \overline{\xi}_\iota &= \mathrm{e}^{\mathrm{i}s\chi}\bar{B}_\xi(\theta) \,\,\,\mathrm{for} \\
    \bar{B}_\xi(\theta) &= \mathrm{i}k\sqrt{2}\,\mathrm{exp}\left(\int\frac{1}{\overbar{m}^2}\left(\alpha - \mathrm{i}s\overbar{m}^3\right)\mathrm{d}\theta\right) \nonumber \\
    &\,\,\,\,\,\,\, \times\int\mathrm{exp}\left(-\int\frac{1}{\overbar{m}^2(\theta^\prime)}\left(\alpha(\theta^\prime) - \mathrm{i}s\overbar{m}^3(\theta^\prime)\right)\mathrm{d}\theta^\prime\right)\frac{1}{\overbar{m}^2(\theta^\prime)}B_\varphi(\theta^\prime)\,\mathrm{d}\theta^\prime.
\end{align}
Again, the bounds of the $\mathrm{d}\theta^\prime$ integral must be chosen to be $\int_0^\theta$ or $-\int_\theta^\pi$ to cancel the $\frac{1}{\sin(\theta/2)}$ or $\frac{1}{\cos(\theta/2)}$ singularity respectively coming from the leading factor. Again, it turns out the integrand of the $\mathrm{d}\theta^\prime$ integral is just $\sin(\theta)$, up to a proportionality constant determined by the integration constant in the indefinite integral. Having determined $\bar{B}_\xi(\theta)$, one could then continue analogously to earlier to determine $\overline{\xi}_o$ and $\varphi_o$. In summary, the following two additional solutions to $\overbar{m}^a\nabla_a\Phi = 0$ are found.
\begin{align}
    \varphi_o^3 &= A_\varphi^3(\theta)\mathrm{e}^{\mathrm{i}\chi/2},\,\,\varphi_\iota^3 = B_\varphi^3(\theta)\mathrm{e}^{\mathrm{i}\chi/2},\,\,\overline{\xi}_o^3 = \bar{A}_\varphi^3(\theta)\mathrm{e}^{\mathrm{i}\chi/2},\,\,\overline{\xi}_\iota^3 = \bar{B}_\xi^3(\theta)\mathrm{e}^{\mathrm{i}\chi/2} \,\,\,\mathrm{and} \\
    \varphi_o^4 &= A_\varphi^4(\theta)\mathrm{e}^{-\mathrm{i}\chi/2},\,\,\varphi_\iota^4 = B_\varphi^4(\theta)\mathrm{e}^{-\mathrm{i}\chi/2},\,\,\overline{\xi}_o^4 = \bar{A}_\varphi^4(\theta)\mathrm{e}^{-\mathrm{i}\chi/2},\,\,\overline{\xi}_\iota^4 = \bar{B}_\xi^4(\theta)\mathrm{e}^{-\mathrm{i}\chi/2}, \,\,\,\mathrm{where} \\
    B_\varphi^3(\theta) &= \mathrm{exp}\left(\int\frac{1}{\overbar{m}^2}\left(\bar{\beta} - \frac{\mathrm{i}\overbar{m}^3}{2}\right)\mathrm{d}\theta\right), \\
    \bar{B}_\xi^3(\theta) &= 2\mathrm{i}k\sqrt{2}\,\mathrm{exp}\left(\int\frac{1}{\overbar{m}^2}\left(\alpha - \frac{\mathrm{i}\overbar{m}^3}{2}\right)\mathrm{d}\theta\right)\sin^2(\theta/2), \\
    \bar{A}_\xi^3(\theta) &= -\mathrm{exp}\left(-\int\frac{1}{\overbar{m}^2}\left(\alpha + \frac{\mathrm{i}\overbar{m}^3}{2}\right)\mathrm{d}\theta\right) \nonumber \\
    &\,\,\,\,\,\,\,\times\int_0^\theta\mathrm{exp}\left(\int\frac{1}{\overbar{m}^2(\theta^\prime)}\left(\alpha(\theta^\prime) + \frac{\mathrm{i}\overbar{m}^3(\theta^\prime)}{2}\right)\mathrm{d}\theta^\prime\right)\frac{\lambda(\theta^\prime)}{\overbar{m}^2(\theta^\prime)}\bar{B}_\xi^3(\theta^\prime)\mathrm{d}\theta^\prime, \\
    A_\varphi^3(\theta) &= \mathrm{exp}\left(-\int\frac{1}{\overbar{m}^2}\left(\bar{\beta} + \frac{\mathrm{i}\overbar{m}^3}{2}\right)\mathrm{d}\theta\right) \nonumber \\
    &\,\,\,\,\,\,\,\times\int_0^\theta\mathrm{exp}\left(\int\frac{1}{\overbar{m}^2(\theta^\prime)}\left(\bar{\beta}(\theta^\prime) + \frac{\mathrm{i}\overbar{m}^3(\theta^\prime)}{2}\right)\mathrm{d}\theta^\prime\right)\frac{\mathrm{i}k\sqrt{2}\bar{A}_\xi^3(\theta^\prime) - \mu(\theta^\prime)B_\varphi^3(\theta^\prime)}{\overbar{m}^2(\theta^\prime)}\mathrm{d}\theta^\prime,
\end{align}
\begin{align}
    B_\varphi^4(\theta) &= \mathrm{exp}\left(\int\frac{1}{\overbar{m}^2}\left(\bar{\beta} + \frac{\mathrm{i}\overbar{m}^3}{2}\right)\mathrm{d}\theta\right), \\
    \bar{B}_\xi^4(\theta) &= 2\mathrm{i}k\sqrt{2}\,\mathrm{exp}\left(\int\frac{1}{\overbar{m}^2}\left(\alpha + \frac{\mathrm{i}\overbar{m}^3}{2}\right)\mathrm{d}\theta\right)\cos^2(\theta/2), \\
    \bar{A}_\xi^4(\theta) &= \mathrm{exp}\left(-\int\frac{1}{\overbar{m}^2}\left(\alpha - \frac{\mathrm{i}\overbar{m}^3}{2}\right)\mathrm{d}\theta\right) \nonumber \\
    &\,\,\,\,\,\,\,\times\int_\theta^\pi\mathrm{exp}\left(\int\frac{1}{\overbar{m}^2(\theta^\prime)}\left(\alpha(\theta^\prime) - \frac{\mathrm{i}\overbar{m}^3(\theta^\prime)}{2}\right)\mathrm{d}\theta^\prime\right)\frac{\lambda(\theta^\prime)}{\overbar{m}^2(\theta^\prime)}\bar{B}_\xi^4(\theta^\prime)\mathrm{d}\theta^\prime \,\,\,\mathrm{and} \\
    A_\varphi^4(\theta) &= -\mathrm{exp}\left(-\int\frac{1}{\overbar{m}^2}\left(\bar{\beta} - \frac{\mathrm{i}\overbar{m}^3}{2}\right)\mathrm{d}\theta\right) \nonumber \\
    &\,\,\,\,\,\,\,\times\int_\theta^\pi\mathrm{exp}\left(\int\frac{1}{\overbar{m}^2(\theta^\prime)}\left(\bar{\beta}(\theta^\prime) - \frac{\mathrm{i}\overbar{m}^3(\theta^\prime)}{2}\right)\mathrm{d}\theta^\prime\right)\frac{\mathrm{i}k\sqrt{2}\bar{A}_\xi^4(\theta^\prime) - \mu(\theta^\prime)B_\varphi^4(\theta^\prime)}{\overbar{m}^2(\theta^\prime)}\mathrm{d}\theta^\prime.
\end{align}
If $S_{v, r_0}$ is generic in the $\Phi^A$ sense, then these four solutions form a basis for the solution space of $\overbar{m}^a\nabla_a\Phi = 0$. It remains only to calculate the quasilocal mass using equations \ref{eq:qPhi}, \ref{eq:tAB} and \ref{eq:m}. Since $\rho = \varphi_\iota^1 = \xi_\iota^1 = \varphi_\iota^2 = \xi_\iota^2 = 0$ and all the $\chi$ integrals are trivial (namely $\int_0^{2\pi}\mathrm{e}^{\mathrm{i}s\chi}\mathrm{d}\chi = 2\pi\delta_{s, 0}$), it can be seen that the only non-zero components in $Q^{AB}$ are
\begin{align}
    Q^{33} &= 8\pi\int_0^\pi\left(\mu(|B_\xi^3|^2 - |B_\varphi^3|^2) + \mathrm{i}k\sqrt{2}(B_\xi^3A_\varphi^3 - \bar{A}_\varphi^3\bar{B}_\xi^3 - A_\xi^3B_\varphi^3 + \bar{B}_\varphi^3\bar{A}_\xi^3)\right)\sqrt{\beta}\,\mathrm{d}\theta, \\
    Q^{44} &= 8\pi\int_0^\pi\left(\mu(|B_\xi^4|^2 - |B_\varphi^4|^2) + \mathrm{i}k\sqrt{2}(B_\xi^4A_\varphi^4 - \bar{A}_\varphi^4\bar{B}_\xi^4 - A_\xi^4B_\varphi^4 + \bar{B}_\varphi^4\bar{A}_\xi^4)\right)\sqrt{\beta}\,\mathrm{d}\theta, \\
    Q^{13} &= \overline{Q^{31}} = -8\pi\mathrm{i}k\sqrt{2}\int_0^\pi\left(\bar{A}_\varphi^1\bar{B}_\xi^3 + A_\xi^1B_\varphi^3\right)\sqrt{\beta}\,\mathrm{d}\theta \,\,\,\mathrm{and} \\
    Q^{24} &= \overline{Q^{42}} = -8\pi\mathrm{i}k\sqrt{2}\int_0^\pi\left(\bar{A}_\varphi^2\bar{B}_\xi^4 + A_\xi^2B_\varphi^4\right)\sqrt{\beta}\,\mathrm{d}\theta, \,\,\,\mathrm{where} \\
    \sqrt{\beta} &= \sqrt{\mathrm{det}(\beta_{\alpha\beta})} = \frac{(r_0^2 + a^2)\sin(\theta)}{\mathcal{Z}}.
\end{align}
Meanwhile, since $T^{AB}$ is constant, it can be evaluated by setting $\theta = \chi = 0$. Then, since $\varphi_\iota^1 = \varphi_\iota^2 = \varphi_\iota^4 = \varphi_o^1 = \xi_\iota^1 = \xi_\iota^2 = \xi_\iota^3 = \xi_o^2 = \xi_o^3 = 0$ at $\theta = 0$ by construction, it follows that the only non-zero components are
\begin{align}
    T^{14} &= -T^{41} = -\sqrt{2}\bar{A}_\xi^1(0)\bar{B}_\xi^4(0), \\
    T^{23} &= -T^{32} = \sqrt{2}A_\varphi^2(0)B_\varphi^3(0) \,\,\,\mathrm{and} \\
    T^{34} &= -T^{43} = -\sqrt{2}B_{\varphi}^3(0)A_{\varphi}^4(0).
\end{align}
Now, all that remains is to evaluate the quasilocal mass,
\begin{align}
    m(S_{v, r_0})^2 &= -\frac{1}{256\pi^2}\mathrm{tr}(QT^{-1}\overbar{Q}\overbar{T}^{-1}),
\end{align}
by numerically integrating the relevant quantities. The result is the pink graph in figure \ref{fig:horizonMass}.

The most striking feature of the graph is that $m(S_{v, r_0})^2 < 0$ for large values of $(r_0, a)$. This is not a contradiction of previous results because $\theta_l = 0$ on the horizon. Therefore $H^aH_a > -\frac{4\Lambda}{3}$, is not purely a limitation of proof technique, but instead a non-trivial physical restriction. It's not yet clear how sharp the restriction is though and whether it's sufficient for the restriction to hold in an averaged or integrated sense.

When $\Lambda = 0$, $m(S)$ reduces to the Dougan-Mason definition, which only requires $\theta_n \leq 0$ to be non-negative. The $\Lambda$ dependent terms that turn the Kerr metric into the Kerr-AdS metric are proportional to $\Lambda r^2$, $\Lambda a^2$ or $\Lambda ra$, in terms of dimensionless quantities. Thus, whenever $r_0^2, a^2, r_0a \ll \frac{1}{\Lambda}$, the quasilocal mass, $m(S_{v, r_0})$, will be only a small correction to the Dougan-Mason quasilocal mass of the Kerr horizon. This is why $m(S_{v, r_0})^2$ only becomes negative in figure \ref{fig:horizonMass} for large values of horizon radius or rotation parameter. Furthermore, even for large $r_0$, if $\Lambda a^2 \ll 1$, the quasilocal mass remains positive because the metric is only slightly perturbed from spherical symmetry, where positivity is guaranteed by section 5.1 of R26.

It should also be mentioned that $m^2 < 0$ is not unprecedented in AdS. In particular, it's explained in sections 6 and 7 of R26 that $m(S)$ appears to be a Casimir type mass and it's known from the representation theory of $\mathfrak{o(3, 2)}$ that $m^2$ can appear negative \cite{Breitenlohner1982, Fronsdal1974}. However, unlike \cite{Breitenlohner1982, Fronsdal1974}, figure \ref{fig:horizonMass} strongly suggests that $m(S_{v, r_0}^2)^2$ is unbounded below. 

More broadly, it's unclear what the ``right" answer should be for the quasilocal mass of the horizon. A few alternatives are provided in figure \ref{fig:horizonMass}. The simplest is just the mass parameter, $M$, in green. The next simplest is the Hawking quasilocal mass \cite{Hawking1968} of the horizon,
\begin{align}
    m_{H}(S_{v, r_0}) &= \sqrt{\frac{A(S_{v, r_0})}{16\pi}}\left(1 - \frac{\Lambda A(S_{v, r_0})}{12\pi} + \frac{1}{2\pi}\int_{S_{v, r_0}}\rho\mu\,\mathrm{d}A\right) \\
    &= \sqrt{\frac{r_0^2 + a^2}{4\mathcal{Z}}}\left(1 - \frac{\Lambda(r_0^2 + a^2)}{3\mathcal{Z}}\right),
\end{align}
in blue. Finally, figure \ref{fig:horizonMass} also plots $m_\infty$, the mass measured at infinity, in orange. From \cite{Gibbons2005}, the global energy and angular momentum of the Kerr-AdS spacetime should be
\begin{align}
    E &= \frac{M}{\mathcal{Z}^2} \,\,\,\mathrm{and}\,\,\, J = \frac{Ma}{\mathcal{Z}^2}.
\end{align}
Therefore, based on the discussion in section 6 of R26, the (Casimir) mass measured at infinity (in $\Lambda = -3$ units) is\footnote{The $E$ and $J$ appearing in section 6 of R26 are the energy and angular momentum defined using Fefferman-Graham expansions. In principle, these could be different to the energy and angular momentum defined using the prescription in \cite{Gibbons2005}. However, in section 4.5 of \cite{Rallabhandi2026b} it's shown that for the 5D, equal angular momentum Myers-Perry black hole, the Fefferman-Graham expressions for $E$ and $J$ match \cite{Kunduri2006}, whose authors in turn demonstrate agreement with \cite{Gibbons2005}. For this reason, it is assumed agreement with \cite{Gibbons2005} also holds in 4D. Since this is all purely for a qualitative comparison, it does not really matter if there is in fact a discrepancy.}
\begin{align}
    m_\infty &= \sqrt{E^2 + J^2} = \frac{M}{\mathcal{Z}^2}\sqrt{1 + a^2}.
\end{align}
It's clear from figure \ref{fig:horizonMass} that in this example the new quasilocal mass behaves very differently to all three alternatives considered.

\begin{appendices}
\section{Frequently used spinor identities}
\label{sec:identities}
The following are some two-component spinor identities used liberally - most are from \cite{Buchbinder1998}.
\begin{align}
    V^{\alpha\dot{\alpha}}W_{\alpha\dot{\alpha}} &= -2V^aW_a \\
    \overline{(\psi_\alpha)} &= \overline{\psi}_{\dot{\alpha}} \\
    \psi_\alpha\chi^\alpha &= - \psi^\alpha\chi_\alpha \\
    (\sigma_a)_{\alpha\dot{\alpha}}(\tilde{\sigma}_b)^{\dot{\alpha}\beta} + (\sigma_b)_{\alpha\dot{\alpha}}(\tilde{\sigma}_a)^{\dot{\alpha}\beta} &= -2g_{ab}\delta\indices{_\alpha^\beta} \\
    (\tilde{\sigma}_a)^{\dot{\alpha}\alpha}(\sigma_b)_{\alpha\dot{\beta}} + (\tilde{\sigma}_b)^{\dot{\alpha}\alpha}(\sigma_a)_{\alpha\dot{\beta}} &= -2g_{ab}\delta\indices{^{\dot{\alpha}}_{\dot{\beta}}} \\
    (\sigma_a)_{\alpha\dot{\alpha}}(\tilde{\sigma}_b)^{\dot{\alpha}\alpha} &= -2g_{ab} \\
    (\sigma^a)_{\alpha\dot{\alpha}}(\tilde{\sigma}_a)^{\dot{\beta}\beta} &= -2\delta\indices{^\beta_\alpha}\delta\indices{^{\dot{\beta}}_{\dot{\alpha}}} \\
    (\sigma_a)_{\alpha\dot{\beta}}(\tilde{\sigma}_b)^{\dot{\beta}\beta}(\sigma_c)_{\beta\dot{\alpha}} &= g_{ca}(\sigma_b)_{\alpha\dot{\alpha}} - g_{bc}(\sigma_a)_{\alpha\dot{\alpha}} - g_{ab}(\sigma_c)_{\alpha\dot{\alpha}} + \mathrm{i}\varepsilon_{abcd}(\sigma^d)_{\alpha\dot{\alpha}} \\
    (\tilde{\sigma}_a)^{\dot{\alpha}\beta}(\sigma_b)_{\beta\dot{\beta}}(\tilde{\sigma}_c)^{\dot{\beta}\alpha} &= g_{ca}(\tilde{\sigma}_b)^{\dot{\alpha}\alpha} - g_{bc}(\tilde{\sigma}_a)^{\dot{\alpha}\alpha} - g_{ab}(\tilde{\sigma}_c)^{\dot{\alpha}\alpha} - \mathrm{i}\varepsilon_{abcd}(\tilde{\sigma}^d)^{\dot{\alpha}\alpha} \\
    \varepsilon_{\alpha\beta}\varepsilon^{\gamma\delta} &= -\left(\delta\indices{^\gamma_\alpha}\delta\indices{^\delta_\beta} - \delta\indices{^\delta_\alpha}\delta\indices{^\gamma_\beta}\right) \\
    (\sigma_{ab})\indices{_\alpha^\beta} &= -\frac{1}{4}((\sigma_a)_{\alpha\dot{\alpha}}(\tilde{\sigma}_b)^{\dot{\alpha}\beta} - (\sigma_b)_{\alpha\dot{\alpha}}(\tilde{\sigma}_a)^{\dot{\alpha}\beta}) \\
    (\tilde{\sigma}_{ab})\indices{^{\dot{\alpha}}_{\dot{\beta}}} &= -\frac{1}{4}((\tilde{\sigma}_a)^{\dot{\alpha}\alpha}(\sigma_b)_{\alpha\dot{\beta}} - (\tilde{\sigma}_b)^{\dot{\alpha}\alpha}(\sigma_a)_{\alpha\dot{\beta}}) \\
    (\sigma_{ab})_{\alpha\beta} &= (\sigma_{ab})_{\beta\alpha} \\
    (\tilde{\sigma}_{ab})_{\dot{\alpha}\dot{\beta}} &= (\tilde{\sigma}_{ab})_{\dot{\beta}\dot{\alpha}} \\
    (\sigma^b)_{\alpha\dot{\alpha}}(\sigma_{ba})_{\beta\gamma} &= \frac{1}{2}(\varepsilon_{\alpha\beta}(\sigma_a)_{\gamma\dot{\alpha}} + \varepsilon_{\alpha\gamma}(\sigma_a)_{\beta\dot{\alpha}})
\end{align}
The Riemann tensor is written in terms of spinors as
\begin{align}
    R_{\alpha\dot{\alpha}\beta\dot{\beta}\gamma\delta} &= \frac{1}{2}(\sigma^a)_{\alpha\dot{\alpha}}(\sigma^b)_{\beta\dot{\beta}}(\sigma^{cd})_{\gamma\delta}R_{abcd}, \\ \overbar{R}_{\alpha\dot{\alpha}\beta\dot{\beta}\dot{\gamma}\dot{\delta}} &= -\frac{1}{2}(\sigma^a)_{\alpha\dot{\alpha}}(\sigma^b)_{\beta\dot{\beta}}(\tilde{\sigma}^{cd})_{\dot{\gamma}\dot{\delta}}R_{abcd} \,\,\,\mathrm{and} \\
    R_{abcd} &= \frac{1}{8}(\tilde{\sigma}_a)^{\dot{\alpha}\alpha}(\tilde{\sigma}_b)^{\dot{\beta}\beta}(\tilde{\sigma}_c)^{\dot{\gamma}\gamma}(\tilde{\sigma}_d)^{\dot{\delta}\delta}(\varepsilon_{\dot{\gamma}\dot{\delta}}R_{\alpha\dot{\alpha}\beta\dot{\beta}\gamma\delta} + \varepsilon_{\gamma\delta}\overbar{R}_{\alpha\dot{\alpha}\beta\dot{\beta}\dot{\gamma}\dot{\delta}}).
\end{align}
This is further decomposed into irreducible components as follows.
\begin{align}
    E_{\alpha\beta\dot{\alpha}\dot{\beta}} &= \frac{1}{2}(\sigma^a)_{\alpha\dot{\alpha}}(\sigma^b)_{\beta\dot{\beta}}\left(R_{ab} - \frac{1}{4}Rg_{ab}\right), \\
    C_{\alpha\beta\gamma\delta} &= \frac{1}{12}((\sigma^{ab})_{\alpha\beta}(\sigma^{cd})_{\gamma\delta} + (\sigma^{ab})_{\alpha\gamma}(\sigma^{cd})_{\delta\beta} + (\sigma^{ab})_{\alpha\delta}(\sigma^{cd})_{\beta\gamma})\left(C_{abcd} - \frac{\mathrm{i}}{2}\varepsilon\indices{_a_b^e^f}C_{efcd}\right), \\
    \overbar{C}_{\dot{\alpha}\dot{\beta}\dot{\gamma}\dot{\delta}} &= \frac{1}{12}((\tilde{\sigma}^{ab})_{\dot{\alpha}\dot{\beta}}(\tilde{\sigma}^{cd})_{\dot{\gamma}\dot{\delta}} + (\tilde{\sigma}^{ab})_{\dot{\alpha}\dot{\gamma}}(\tilde{\sigma}^{cd})_{\dot{\delta}\dot{\beta}} + (\tilde{\sigma}^{ab})_{\dot{\alpha}\dot{\delta}}(\tilde{\sigma}^{cd})_{\dot{\beta}\dot{\gamma}})\left(C_{abcd} + \frac{\mathrm{i}}{2}\varepsilon\indices{_a_b^e^f}C_{efcd}\right), \\
    R_{\alpha\dot{\alpha}\beta\dot{\beta}\gamma\delta} &= \varepsilon_{\dot{\alpha}\dot{\beta}}C_{\alpha\beta\gamma\delta} + \varepsilon_{\alpha\beta}E_{\gamma\delta\dot{\alpha}\dot{\beta}} + \frac{1}{12}\varepsilon_{\dot{\alpha}\dot{\beta}}(\varepsilon_{\alpha\gamma}\varepsilon_{\beta\delta} + \varepsilon_{\alpha\delta}\varepsilon_{\beta\gamma})R \,\,\,\mathrm{and} \\
    \overbar{R}_{\alpha\dot{\alpha}\beta\dot{\beta}\dot{\gamma}\dot{\delta}} &= \varepsilon_{\alpha\beta}\overbar{C}_{\dot{\alpha}\dot{\beta}\dot{\gamma}\dot{\delta}} + \varepsilon_{\dot{\alpha}\dot{\beta}}E_{\alpha\beta\dot{\gamma}\dot{\delta}} + \frac{1}{12}\varepsilon_{\alpha\beta}(\varepsilon_{\dot{\alpha}\dot{\gamma}}\varepsilon_{\dot{\beta}\dot{\delta}} + \varepsilon_{\dot{\alpha}\dot{\delta}}\varepsilon_{\dot{\beta}\dot{\gamma}})R.
\end{align}
These irreducible components have the following symmetries.
\begin{align}
    R_{\alpha\dot{\alpha}\beta\dot{\beta}\gamma\delta} &= R_{\alpha\dot{\alpha}\beta\dot{\beta}\delta\gamma} \\
    R_{\alpha\dot{\alpha}\beta\dot{\beta}\gamma\delta} &= - R_{\beta\dot{\beta}\alpha\dot{\alpha}\gamma\delta} \\
    C_{\alpha\beta\gamma\delta} &= C_{(\alpha\beta\gamma\delta)} \\
    E_{\alpha\beta\dot{\alpha}\dot{\beta}} &= E_{(\alpha\beta)(\dot{\alpha}\dot{\beta})}
\end{align}
Analogous equations hold for the corresponding complex conjugates, $\overbar{C}_{\dot{\alpha}\dot{\beta}\dot{\gamma}\dot{\delta}}$ and $\overbar{R}_{\alpha\dot{\alpha}\beta\dot{\beta}\dot{\gamma}\dot{\delta}}$. 
\newline
Finally, the NP coefficients take the following forms in terms of GHP variables.
\begin{align}
    \sqrt{2}\mu &= \sqrt{2}\overbar{m}^a\delta n_a = \bar{\iota}^{\dot{\alpha}}\delta\bar{\iota}_{\dot{\alpha}} \\
    \sqrt{2}\rho &= -\sqrt{2}m^a\bar{\delta}l_a = \bar{o}^{\dot{\alpha}}\bar{\delta}\bar{o}_{\dot{\alpha}} \\
    \sqrt{2}\alpha &= \frac{1}{\sqrt{2}}\left(\overbar{m}^a\bar{\delta}m_a - n^a\bar{\delta}l_a\right) = \bar{\iota}^{\dot{\alpha}}\bar{\delta}\bar{o}_{\dot{\alpha}} \\
    \sqrt{2}\beta &= \frac{1}{\sqrt{2}}\left(\overbar{m}^a\delta m_a - n^a\delta l_a\right) = \bar{\iota}^{\dot{\alpha}}\delta\bar{o}_{\dot{\alpha}} \\
    \sqrt{2}\sigma &= -\sqrt{2}m^a\delta l_a = \bar{o}^{\dot{\alpha}}\delta\bar{o}_{\dot{\alpha}} \\
    \sqrt{2}\lambda &= \sqrt{2}\overbar{m}^a\bar{\delta}n_a = \bar{\iota}^{\dot{\alpha}}\bar{\delta}\bar{\iota}_{\dot{\alpha}} \\
    \sqrt{2}\kappa &= - \sqrt{2}m^aDl_a = \bar{o}^{\dot{\alpha}}D\bar{o}_{\dot{\alpha}} \\
    \sqrt{2}\varepsilon &= \frac{1}{\sqrt{2}}(\overbar{m}^aDm_a - n^aDl_a) = \bar{\iota}^{\dot{\alpha}}D\overbar{o}_{\dot{\alpha}} \\
    \sqrt{2}\tau &= -\sqrt{2}m^a\Delta l_a = \bar{o}^{\dot{\alpha}}\Delta\bar{o}_{\dot{\alpha}} \\
    \sqrt{2}\nu &= \sqrt{2}\overbar{m}^a\Delta n_a = \bar{\iota}^{\dot{\alpha}}\Delta\bar{\iota}_{\dot{\alpha}} \\
    \sqrt{2}\gamma &= \frac{1}{\sqrt{2}}(\overbar{m}^a\Delta m_a - n^a\Delta l_a) = \bar{\iota}^{\dot{\alpha}}\Delta\bar{o}_{\dot{\alpha}} \\
    \sqrt{2}\pi &= \sqrt{2}\overbar{m}^aDn_a = \bar{\iota}^{\dot{\alpha}}D\bar{\iota}_{\dot{\alpha}}
\end{align} 

\section{Data availability}
\label{sec:data}
\url{https://github.com/VirinchiRallabhandi/KerrAdSHorizon} contains a \textit{Mathematica} file for reproducing the results of section \ref{sec:kerrAdSHorizon}. The notebook includes all the numerical integrals, several long expressions which weren't given in full in the text and any other results required for producing figure \ref{fig:horizonMass}.

\section{Acknowledgments} 
I'd like to thank Alex Colling, Maciej Dunajski, James Lucietti, Lionel Mason, Aidan McSharry, Harvey Reall and Paul Tod for numerous helpful discussions and comments.

This work was initiated while I was a PhD student at the University of Edinburgh, supported by a School of Mathematics Studentship. 

The work was continued during the Simons Programme on Twistor Theory and its Applications in Poland. I was supported by the Simons Foundation grant SFI-MPS-T-Institutes-00010825, and by the State Treasury funds as part of a task commissioned by the Minister of Science and Higher Education under the project Organization of the Simons Semesters at the Banach Center - New Energies in 2026- 2028 (MNiSW/2025/DAP/491).

This paper was then concluded during a research visit to the University of Western Australia, funded by the Australian Mathematical Society's Lift-off Fellowship programme.

\end{appendices}

\addcontentsline{toc}{section}{References}
\bibliographystyle{unsrt}
\bibliography{references}

\end{document}